\documentclass{aa}  

\usepackage{graphicx}
\usepackage{txfonts}
\usepackage{lipsum}
\usepackage{subcaption}         
\usepackage{lscape}             
\usepackage{placeins}           
                                
\usepackage[colorlinks=true, linkcolor=blue, citecolor=blue, urlcolor=blue]{hyperref}
\usepackage{siunitx,amsmath,multirow,multicol}
\DeclareMathOperator*{\argmin}{argmin}
\graphicspath{{figures/}}

\begin{document}

   
\title{Microcanonical multifractal analysis of molecular cloud Lynds 291}


%
%
%

\author{
    Sheng Zheng\inst{1,2,3}\corrauth{zsh@ctgu.edu.cn}
    \and Junjie He\inst{1,3}\email{junjie0917@qq.com}
    \and Ji Yang\inst{4}\corrauth{jiyang@pmo.ac.cn}
    \and Lu Yang\inst{2,3}\email{yanglu20020304@163.com}
    \and Yao Huang\inst{2,3}\email{huangyao@ctgu.edu.cn}
    \and Zhiwei Chen\inst{2,3}\email{chenzhiwei@ctgu.edu.cn}
    \and Dejian Liu\inst{2,3}\email{liudejian@ctgu.edu.cn}
    \and Xiangyun Zeng\inst{2,3}\email{xyzeng2018@ctgu.edu.cn}
    \and Shaobo Zhang\inst{4}\email{shbzhang@pmo.ac.cn}
    \and Qing-Zeng Yan\inst{4}\email{qzyan@pmo.ac.cn}
}

\institute{
    College of Electrical Engineering, China Three Gorges University, Yichang, 443002, China
    \and College of Mathematics and Physics, China Three Gorges University, Yichang, 443002, China
    \and Center for Astronomy and Space Sciences, China Three Gorges University, Yichang, 443002, China
    \and Purple Mountain Observatory and Key Laboratory of Radio Astronomy, Chinese Academy of Sciences, Nanjing 210033, China
}

\date{Received 23 November 2025 / Accepted 18 December 2026}

 
\abstract
{
Understanding the turbulent properties and hierarchical structures of molecular clouds (MCs) is essential to probe the initial conditions of star formation and the evolution of MCs. As one of the primary tracers of MCs, CO emission lines provide a critical probe into the gas dynamics and density distributions across various scales. However, quantitatively characterizing the complex and hierarchical structures of MCs, particularly those driven by multi-scale turbulence, remains a fundamental challenge in astrophysical studies.
}
{
To overcome these limitations, we applied a Microcanonical Multifractal Analysis (MMA) framework to the integrated intensity maps and further extended this analysis to the 3D PPV cubes derived from the $^{12}$CO and $^{13}$CO (J=1--0) emission of the Lynds 291 cloud. This approach characterizes cloud structures through the spatial distribution of singularity exponents, avoids dependence on large ensembles, and reduces computational complexity.
}
{
We first applied sparse gradient filtering (SGF) to suppress noise and enhance weak structures. We then characterized the multifractal properties by evaluating local scaling behavior and scale invariance. Furthermore, we analyzed the distribution of singularity exponents $h(\mathbf{x})$ through reconstruction based on the most singular components (MSCs). Finally, we compared the singularity spectra $D(h)$ across various tracers, subregions, and data products to discern consistent patterns.
}
{
We found that both the integrated intensity map and the PPV cube of the target region show multifractal behavior. The singularity spectra $D(h)$ of different subregions exhibit variations in their minimum singularity exponents $h_\mathrm{min}$, dispersion $\sigma_h$, and spectral asymmetries, with $h_\mathrm{min}$ and $\sigma_h$ correlating with the statistical properties of the local emission intensities. The multifractal properties derived from the PPV cube differ from those obtained from the integrated intensity map, with the PPV spectra generally exhibiting higher $D_\mathrm{min}$ values, and modified spectral asymmetries in several subregions. Furthermore, the results derived from different tracers exhibit distinct differences. In addition, the diversity of spectral asymmetries indicates that the singularity spectra $D(h)$ cannot be consistently represented by a single process model.
}
{
The PPV cube exhibits multifractal properties that differ from those of the integrated intensity map, and the multifractal characteristics vary among different subregions. In addition, the singularity spectra $D(h)$ reveal the varying sensitivities of different tracers in probing the density structures within the MC; they further suggest that, besides turbulence, gravitational, magnetic, and other physical effects may significantly contribute to the observed structural complexity. The MMA framework, combined with appropriate preprocessing such as SGF, provides a potential tool for future investigations of turbulent characteristics across different MCs.
}


\authorrunning{Zheng et al.}
\maketitle
\nolinenumbers

\section{Introduction}

Molecular clouds (MCs) are the primary sites of star formation and key nodes in the interstellar material cycle \citep{1937ApJ....86..483S, 1963Natur.200..829W, 1970ApJ...161L..81C, 2015ARA&A..53..583H, 2020ApJ...898...80Y}. As complex magnetohydrodynamic (MHD) systems, MCs exhibit a hierarchical nature -- spanning from giant molecular clouds ($\sim 100$~pc) to dense cores ($< 1$~pc) -- driven by the interplay of gravity, magnetic fields, and turbulence \citep{2007ARA&A..45..565M, 1981MNRAS.194..809L}. Turbulence, in particular, regulates star formation by mediating energy cascades, inducing density fluctuations that influence the initial mass function (IMF), and modulating angular momentum transfer \citep{2014prpl.conf...77P, 2015MNRAS.449.2259L}. Quantitatively characterizing this structural complexity remains a fundamental challenge. Fractal theory, which connects geometric self-similarity to dynamical states, offers a robust framework for investigating the turbulence-driven heterogeneity of MCs \citep{2018MNRAS.481..509E}.

Since \citet{1981MNRAS.194..809L} identified universal self-similarity in MCs, extensive studies have confirmed scale invariance properties across the ISM. However, the detection of characteristic scales -- such as the \SIrange{0.5}{1.2}{pc} scale in Cygnus-X \citep{1998A&A...336..697S} -- indicates that physical processes like gravity and stellar feedback break this monofractal symmetry. Consequently, monofractal models become inadequate for describing MC heterogeneity, necessitating a multifractal framework to capture local singularity exponents $h(\mathbf{x})$ and the singularity spectrum $D(h)$ \citep{1995tlan.book.....F, 2006JCoPh.216..362T}. Traditionally, the canonical multifractal analysis (CMA) derived $D(h)$ through statistical averaging and Legendre transforms \citep{1995PhyA..213..232A}. However, CMA's reliance on multiple temporal phases or ensemble averages makes it impractical for individual astronomical observations, where multi-epoch data are rarely available.

Microcanonical multifractal analysis (MMA) addresses the limitations of canonical approaches by establishing a direct link between geometric decomposition and statistical description without relying on statistical averaging \citep{2008JPhA...41a5501T}. Using the pointwise characterization of local singularity exponents $h(\mathbf{x})$, MMA effectively quantifies structural heterogeneity and turbulence properties from single observational datasets. Recent applications to \textit{Herschel} far-infrared data and MHD simulations demonstrate that MMA, often coupled with sparse gradient filtering (SGF), can accurately resolve multifractal structures and anisotropic turbulence in MCs \citep{2021A&A...649A..33Y, 2024A&A...688A..91R}. These studies reveal a density-dependent divergence in singularity spectra $D(h)$: low-density regions exhibit asymmetric spectra characteristic of a log-Poisson process, indicating complex filamentary intermittency; in contrast, high-density regions converge toward the symmetric profiles associated with a log-normal process. These findings establish MMA as a quantitative framework for probing the hierarchical evolution and dynamical intermittency of the interstellar medium (ISM).

The aforementioned dust emission effectively traces the overall distribution of dust column density, a comprehensive understanding of the physical state and dynamical processes of MCs necessitates additional observational probes. As the second most abundant molecule in MCs and easily excited at low kinetic temperatures, carbon monoxide (CO) serves as a vital tracer of molecular gas \citep{1974ApJ...189..441G, 1998ApJS..115..241H, 2013ARA&A..51..207B}. CO (J=1--0) line emission provides structural information in the three-dimensional position-position-velocity (PPV) space, effectively resolving MCs overlap along the line of sight in the position-position space. Furthermore, the velocity of CO line emission yields deeper insights into the dynamic evolution and spatial structural properties of MCs \citep{1984ApJ...284..176S, 2005ApJ...625..864Z, 2019MNRAS.485.4509L, 1971ApJ...168L.107S, 2017ApJ...834...57M, 2019MNRAS.483.4291C, 2019MNRAS.488.1501G}.

This study applies the MMA framework to the $^{12}$CO and $^{13}$CO (J=1--0) molecular line data from the Milky Way Imaging Scroll Painting (MWISP) survey of CO gas along the Galactic plane \citep{2019ApJS..240....9S, 2026ApJS..282...65Y}. Utilizing MWISP $^{12}$CO data, \citet{2025MNRAS.539.3617Y} applied the box-counting method to reveal that fractal dimensions within MCs exhibit temperature-dependent variations and abrupt changes, providing evidence for their multifractal nature. Meanwhile, \citet{2025ApJ...979...65M} analyzed $^{13}$CO velocity structure functions (VSFs), finding power-law scaling across scales of \SIrange{0.1}{10}{pc} in 60\% of samples. Although their results align with intermittent compressible turbulence models, VSFs remain limited in quantifying how turbulence specifically shapes complex hierarchical structures. In this study, MMA was first applied to the integrated intensity maps derived from the $^{12}$CO and $^{13}$CO data. Since PPV cubes retain additional velocity information and provide a more complete representation of the spatial–kinematic structure, we further extended the MMA framework to analyze the full 3D PPV data, focusing on the joint statistical properties in the combined space–velocity domain. We confirmed the multifractal nature of $^{12}$CO and $^{13}$CO data by analyzing local scaling behavior, scale invariance, and reconstructability. The MMA approach simultaneously yields the singularity exponents $h(\mathbf{x})$ and the singularity spectrum $D(h)$. The singularity spectrum $D(h)$ quantifies intermittency and structural hierarchy through its shape parameters, thereby providing a quantitative link between turbulent cascade processes and the hierarchical organization of MCs.

This work is organized as follows. Section~\ref{sec:data} introduces the MWISP CO data used in this work. In Section~\ref{sec:exp_m0_1} we validate the multifractality of the integrated intensity map. Sections~\ref{sec:exp_m0_2} and~\ref{sec:exp_ppv} describe further applications of the method to CO integrated intensity maps and PPV cubes, respectively. Finally, Section~\ref{sec:conclusion} summarizes the main conclusions of this study.

\section{CO molecular line data from MWISP}
\label{sec:data}

The MWISP\footnote{\url{http://english.dlh.pmo.cas.cn/ic/in/}} survey is an unbiased CO survey of the northern Galactic plane, conducted with the $3\times3$ multibeam sideband-separating Superconducting SpectroScopic Array Receiver \citep{2012ITTST...2..593S}, mounted on the 13.7 m millimeter-wavelength telescope of Purple Mountain Observatory at Delingha, China \citep{2019ApJS..240....9S, 2026ApJS..282...65Y}. The telescope has a half-power beam width of $\sim52\arcsec$ at $110~\mathrm{GHz}$ and $\sim50\arcsec$ at $115~\mathrm{GHz}$. Simultaneous observations of the ${}^{12}$CO (J=1--0), ${}^{13}$CO (J=1--0), and C${}^{18}$O (J=1--0) emission lines are taken in position-switch On-the-fly mode \citep{2018AcASn..59....3S}. The MWISP data release 1 fully covered 2310 deg$^2$ within the Galactic longitude ($l$) and latitude ($b$) range of $9\fdg75 \leqslant l \leqslant 229\fdg75$ and $|b| \leqslant 5\fdg25$ \citep{2026ApJS..282...65Y}. The MWISP data were regridded into regular 3D data cubes in $l-b-V_\mathrm{LSR}$ with a pixel size of $30\arcsec$ in $l-b$ axes and $\sim0.16~\mathrm{km\,s^{-1}}$ in $V_\mathrm{LSR}$ axis. The median rms noise is 0.47, 0.25 and 0.25 K for $^{12}$CO, $^{13}$CO and C$^{18}$O, respectively \citep{2026ApJS..282...65Y}.

\begin{figure}[t!]
	\centering
	\includegraphics[width=\linewidth]{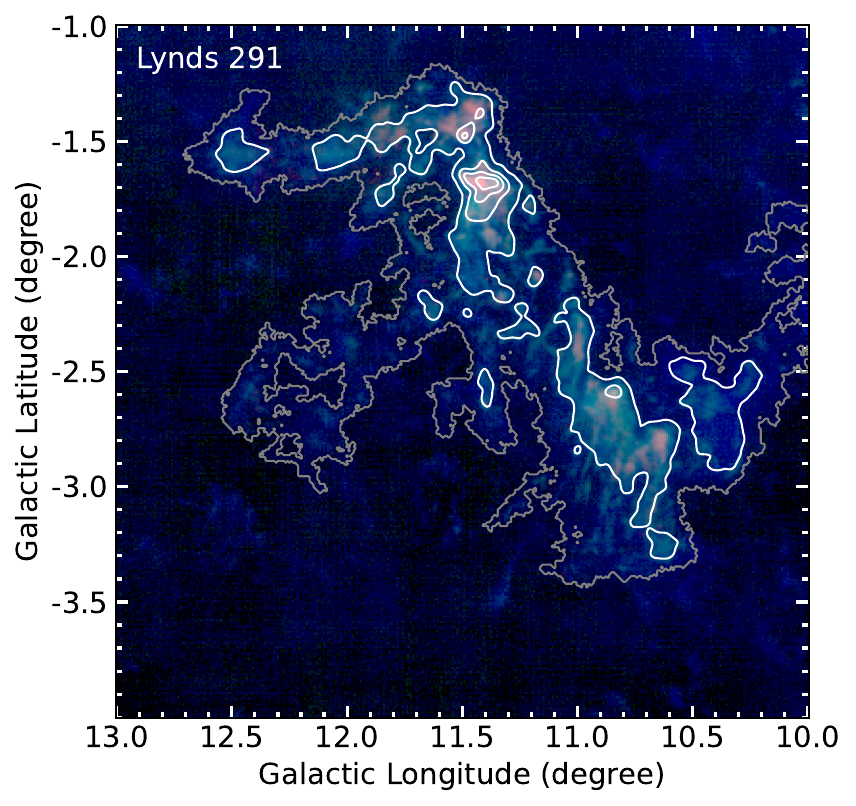}
	\caption{
    Composite RGB image of the integrated intensity maps $W_\mathrm{CO}$ for the C$^{18}$O (Red), $^{13}$CO (Green), and $^{12}$CO (Blue) emission in logarithmic scale, overlaid with the white contours for $^{12}$CO integrated intensity emission at levels of $20,\,65,\,110,\,155,\,200\,\mathrm{K\,km\,s^{-1}}$. The boundary of L291, outlined by the gray contour, is determined by applying the DBSCAN method to the $^{12}$CO integrated intensity map \citep{2026RAA....26i5016M}.
    }
	\label{fig:integrated_map}
\end{figure}

In this work, we select subsets of the MWISP $^{12}$CO (J=1--0) and $^{13}$CO (J=1--0) data for analysis. These two transitions provide complementary information on the cloud structure, with $^{12}$CO (J=1--0) tracing more extended emission and $^{13}$CO (J=1--0) probing relatively denser regions. In particular, we use the MWISP $^{12}$CO (J=1--0) and $^{13}$CO (J=1--0) data of the Lynds 291 cloud \citep{1962ApJS....7....1L, 2008hsf2.book.....R} for our analysis. The Lynds 291 (hereafter L291) cloud is located around the Galactic coordinates $l\sim11\degr$, $b\sim-2\degr$. The $^{12}$CO (J=1--0) emission of L291 stands out as the strongest peak among all components along the same line of sight. Its $^{12}$CO (J=1--0) emission peaks at $\sim11.6\,\mathrm{km\,s^{-1}}$, and spans from $\sim0\,\mathrm{km\,s^{-1}}$ to $20\,\mathrm{km\,s^{-1}}$ \citep{1999PASJ...51..819S}. Fig.~\ref{fig:integrated_map} shows the RGB composite image of L291, made from the integrated intensity maps of C$^{18}$O (Red), $^{13}$CO (Green), and $^{12}$CO (Blue) emission. The parallax-based distance to L291 is $1302^{+7}_{-8}~\mathrm{pc}$ \citep{2026RAA....26i5016M}, consistent with the distances measured by previous studies \citep{2019ApJ...885..131R, 2020A&A...633A..51Z, 2020MNRAS.493..351C, 2023ApJS..265...59Z}. L291 comprises a giant molecular cloud with approximate dimensions of $\sim68\,\mathrm{pc} \times 52\,\mathrm{pc}$ and a mass of $\sim8.9\times10^4\,M_\sun$ \citep{2026RAA....26i5016M}.

\section{Validation of multifractality in the integrated intensity map}
\label{sec:exp_m0_1}

\subsection{Local scaling behavior and scale invariance}

As a prerequisite for multifractal analysis, we first examined the local scaling behavior and scale invariance of the integrated intensity maps of $^{12}$CO and $^{13}$CO to assess the presence of multifractality, as required by the MMA framework \citep{2008JPhA...41a5501T}. In addition, the associated data preprocessing procedures are also summarized in this subsection.

To mitigate the impact of noise on the multifractal analysis, we first applied a $3\times3$ median filter to the 2D integrated intensity maps, which were constructed by integrating masked PPV cubes along the velocity axis. This step was intended to suppress isolated outliers and local intensity irregularities, particularly those near the cloud boundaries introduced by the masking procedure. We then applied sparse gradient filtering \citep[SGF;][]{2015ITVCG..21..743B} to further reduce noise while preserving the underlying structural information. This method obtains a filtered field $u$ by minimizing the total variation functional: 
\begin{equation}
    \argmin_{u}~\| s - u \|_2^2 + \lambda \| \nabla u\|_1,
\end{equation}
where the first term, $\| s - u \|_2^2$, enforces fidelity to the observed data, while the second term, $\| \nabla u\|_1$, preserves sharp transitions through sparse gradient regularization. The regularization parameter $\lambda$ controls the trade-off between noise suppression and structural preservation. This optimization is solved via half-quadratic splitting \citep{1995ITIP....4..932G}, and the algorithm has been demonstrated to avoid introducing artificial gradients \citep{2021A&A...649A..33Y}. 

\begin{figure*}
    \centering
    \includegraphics[height=5.32cm]{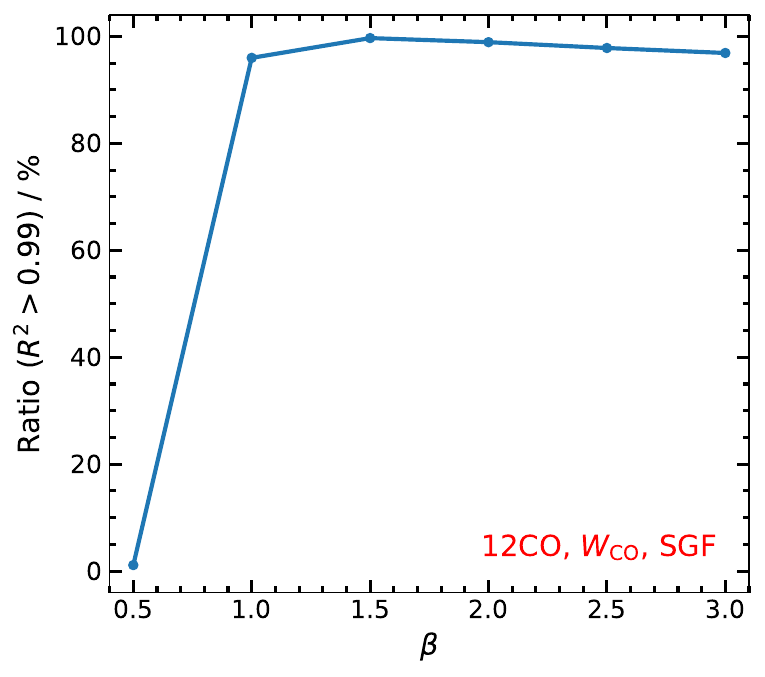}
    \includegraphics[height=5.32cm]{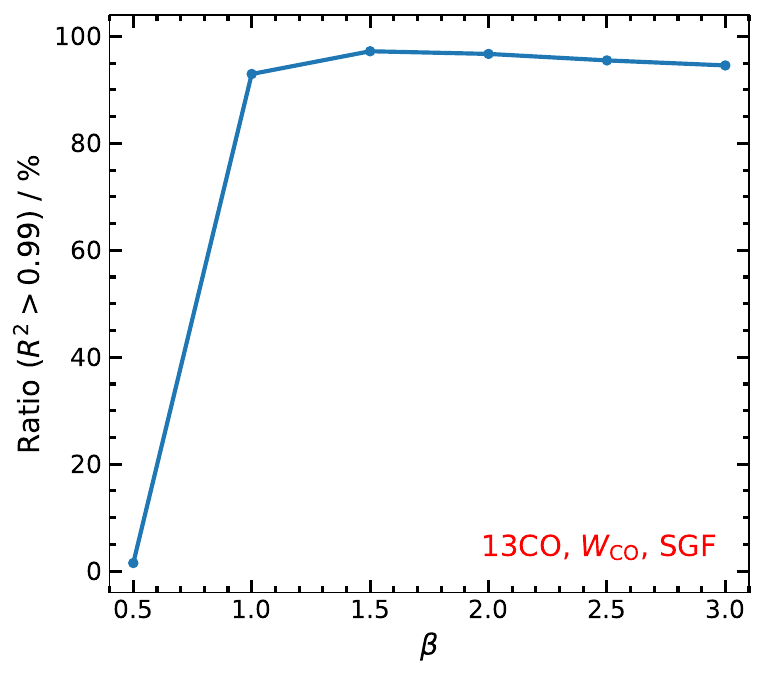}
    \includegraphics[height=5.32cm]{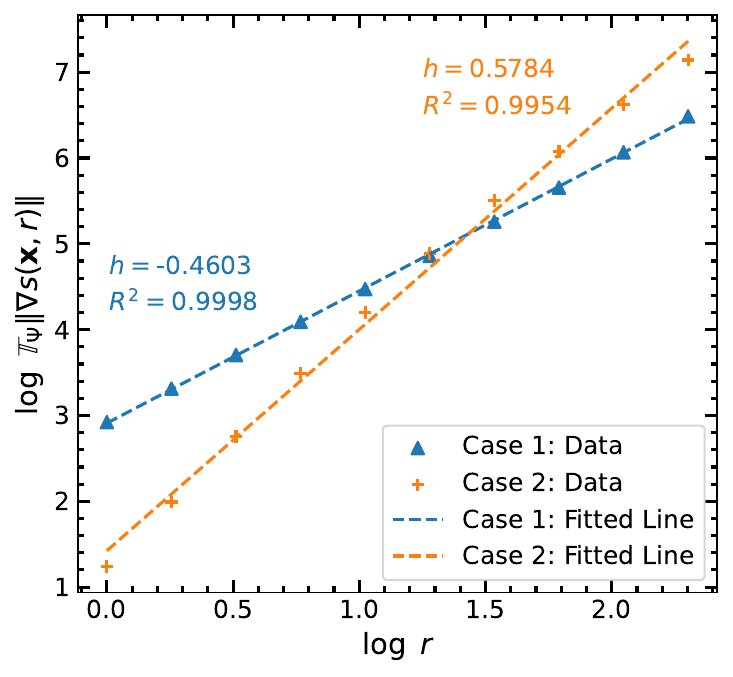}
    \caption{
    Verification of the local scaling behavior of the $W_\mathrm{CO}$ map using the gradient modulus wavelet projection (GMWP) with a $\beta$-Lorentz wavelet. \textit{Left and Middle}: Fitting performance obtained for different values of the parameter $\beta$, evaluated using the coefficient of determination $R^2$ (see Eq.~(\ref{eq:r2})). In both cases, the highest scaling consistency is achieved at $\beta = 1.5$, reaching 99.68\% (\textit{left}) and 97.22\% (\textit{middle}), respectively. These results indicate that the vast majority of pixels in the L291 cloud exhibit well-defined local scaling behavior. \textit{Right}: Representative scaling relations for two arbitrary pixels exhibiting positive and negative singularity exponents $h$, respectively.
    }
    \label{fig:local_scaling_m0}
\end{figure*}

\begin{figure*}
    \centering
    \includegraphics[width=0.45\linewidth]{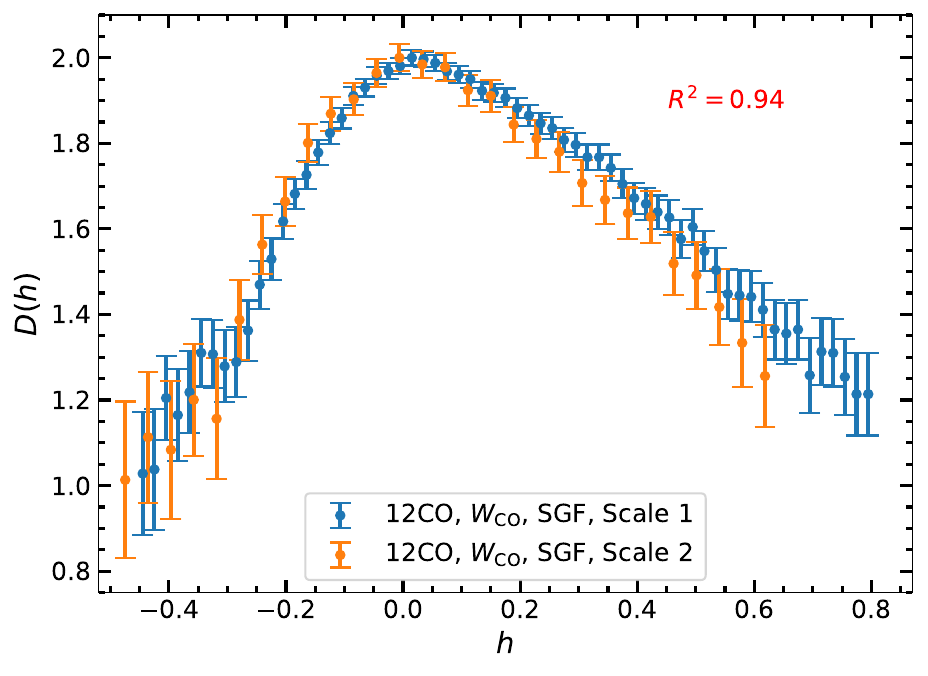}
    \includegraphics[width=0.45\linewidth]{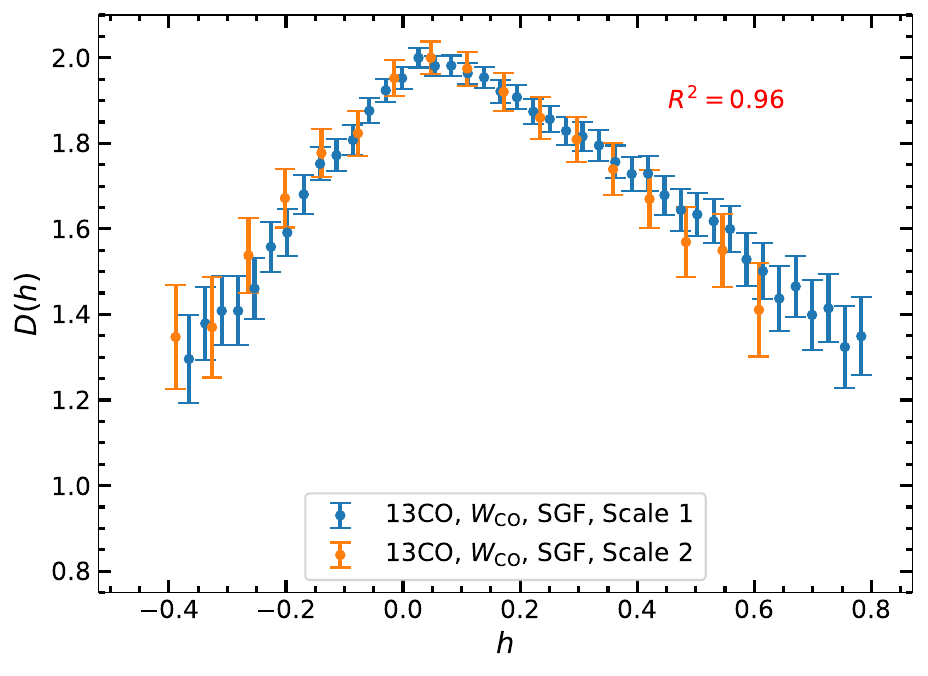}
    \caption{
    Scale invariance assessment of the $W_\mathrm{CO}$ map using the local correlation singularity measure (LCSM). The analysis is performed at the original spatial resolution and at a $0.5 \times$ downsampled version. The resulting fits yield coefficients of determination of $R^2 = 0.94$ and $R^2 = 0.96$, respectively.
    }
    \label{fig:scale_invariance_m0}
\end{figure*}

The local scaling behavior was evaluated using the gradient modulus wavelet projection \citep[GMWP;][]{2006JCoPh.216..362T}. This method estimates the singularity exponent $h$ and the associated local scaling behavior by examining the log-linear relationship between the wavelet projection $\mathbb{T}_\Psi \| \nabla s (\mathbf{x}, r) \|$ and the scale parameter $r$ across multiple scales. Specifically, ten logarithmically spaced scales were sampled within the interval $[r_1, r_2]$, where $r_1 = 1$ and $\kappa = r_2 / r_1 = 10$. The analysis employed the $\beta$-Lorentzian wavelet defined as 
\begin{equation}
    L_\beta (\mathbf{x}) = \frac{1}{(1 + \| \mathbf{x} \|^2)^\beta}.
\end{equation}
To quantify the numerical reliability of the local scaling estimation, the goodness-of-fit on a pixel-by-pixel basis across the entire cloud was evaluated using the coefficient of determination $R^2$, defined as follows:
\begin{equation}\label{eq:r2}
	R^2 = 1 - \frac{\| \mathbf{y} - \hat{\mathbf{y}} \|_2^2}{\| \mathbf{y} - \bar{y} \|_2^2},
\end{equation}
where $\mathbf{y}$ and $\hat{\mathbf{y}}$ denote the observed and predicted values, respectively, and $\bar{y}$ represents the mean of the observed values. A higher $R^2$ value indicates a stronger agreement between the fitted model and the observational data. In this analysis, the parameter $\beta$ varied from 0.5 to 3.0. For each $\beta$ value, we computed the fraction of pixels satisfying $R^2 > 0.99$, as shown in Fig.~\ref{fig:local_scaling_m0}.

For both tracers, the GMWP analysis provided the best overall fit quality at $\beta = 1.5$. At this value, the fraction of pixels with $R^2 > 0.99$ reached 99.68\% for $^{12}$CO and 97.22\% for $^{13}$CO (see the left and middle panels of Fig.~\ref{fig:local_scaling_m0}). Furthermore, the pixelwise estimation indicated that the local scaling relation was well satisfied within the analyzed scaling range, which is consistent with the expected multifractal behavior of the data. As illustrated in the right panel of Fig.~\ref{fig:local_scaling_m0}, both positive and negative $h$ values yielded fits with $R^2 > 0.99$. Here, the term ``fit quality'' refers specifically to the numerical stability and error control of the parameter estimation, which serves as an indicator of the robustness of the algorithm. 

\begin{figure*}
    \centering
    \includegraphics[width=0.96\linewidth]{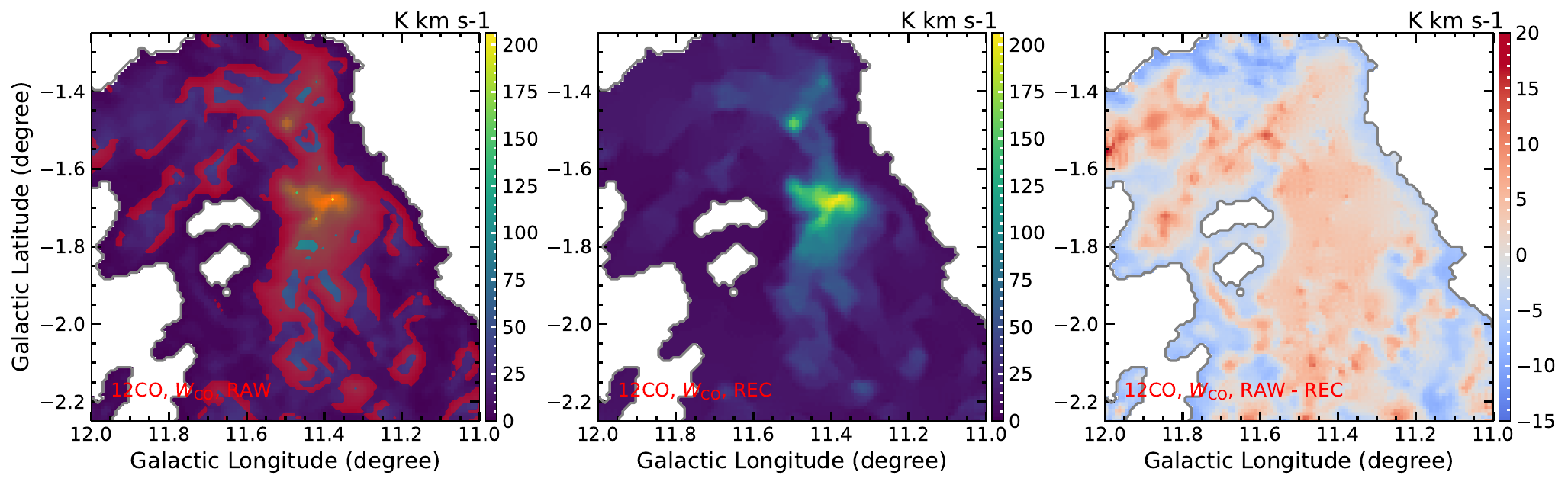}
    \includegraphics[width=0.96\linewidth]{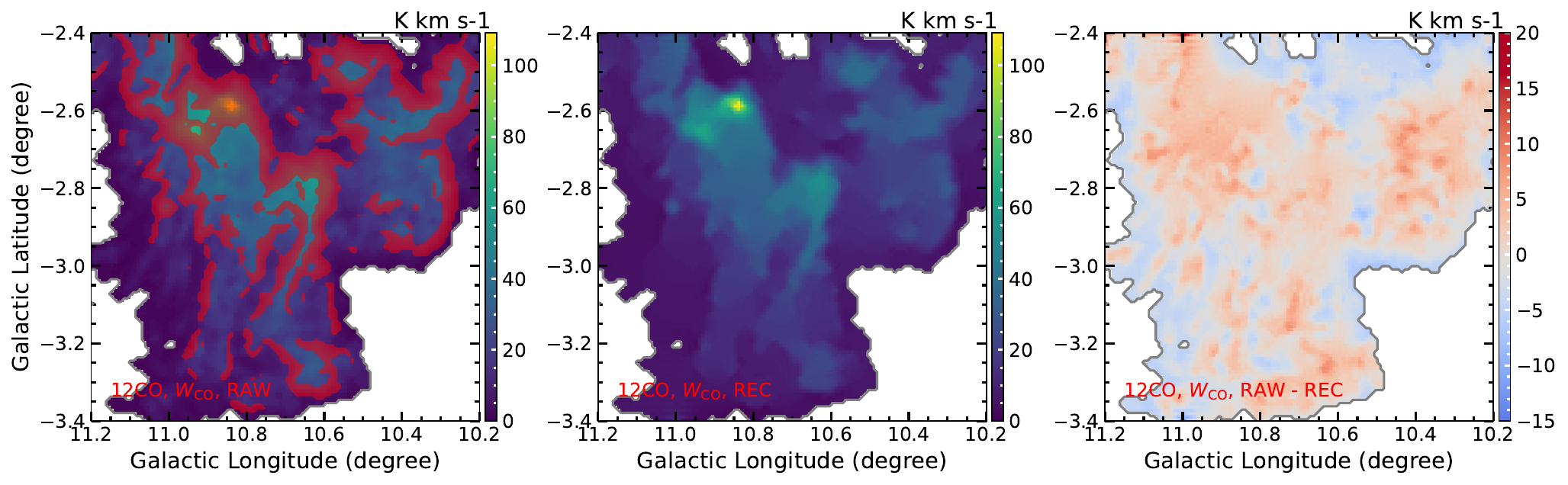}
    \caption{
    Local reconstruction analysis of the $^{12}$CO $W_\mathrm{CO}$ map. Two representative subregions are selected for comparison. Panels from left to right show the raw, reconstructed (derived from the most singular components, MSCs), and corresponding residual maps. The gray contour delineates the L291 cloud boundary, while identified MSCs are overlaid in red on the raw map to illustrate their spatial distribution.
    }
    \label{fig:recon_comparison}
\end{figure*}

The scale invariance was further assessed using the local correlation singularity measure (LCSM) method developed by \citet{2013IJCMB..90.1693P}. This method directly estimates the local singularity exponents $h({\bf x})$ based on the predictability and reconstructibility of a signal. For the integrated intensity maps, we set $d = 2$, corresponding to a five-point neighborhood comprising the central pixel and its four nearest neighbors along the two coordinate axes. The LCSM calculation procedure for both 2D and 3D data is detailed in Appendix~\ref{app:lcsm}. At a reference scale $r_0$ within the inertial range, the singularity spectrum $D(h)$ is derived from the histogram $\rho_{r_0}(h)$ of the singularity exponent map $h(\mathbf{x})$ as 
\begin{equation}\label{eq:Dh}
	D(h) = d - \frac{\log (\rho_{r_0}(h) / \rho_{r_0}^\mathrm{M})}{\log r_0},
\end{equation}
where $\rho_{r_0}^\mathrm{M} = \max \{ \rho_{r_0}(h) \}$ and $d$ denotes the embedding dimension, which is set to 2 for the $W_\mathrm{CO}$ maps. The uncertainty associated with the estimated spectrum is given by \citep{2006JCoPh.216..362T}
\begin{equation}
    \delta D(h) = \frac{3}{|\log r_0|} \cdot \frac{1}{\sqrt{N_h}},
\end{equation}
where $N_h$ represents the number of samples associated with a given value of $h$. We compared the singularity spectra $D(h)$, including error bars derived from the original resolution data, with those obtained from a $0.5 \times$ downsampled version. The consistency was also quantified using the uncertainty-weighted coefficient of determination $R^2$ (see Eq.~(\ref{eq:r2})), as shown in Fig.~\ref{fig:scale_invariance_m0}. Given the associated uncertainties, the $R^2$ values -- 0.94 for $^{12}$CO and 0.96 for $^{13}$CO -- indicate that the cloud structures remain consistent across the investigated scales, supporting the presence of statistical scale invariance.

\subsection{Reconstruction analysis}

\begin{figure}[t!]
    \centering
    \includegraphics[width=0.9\linewidth]{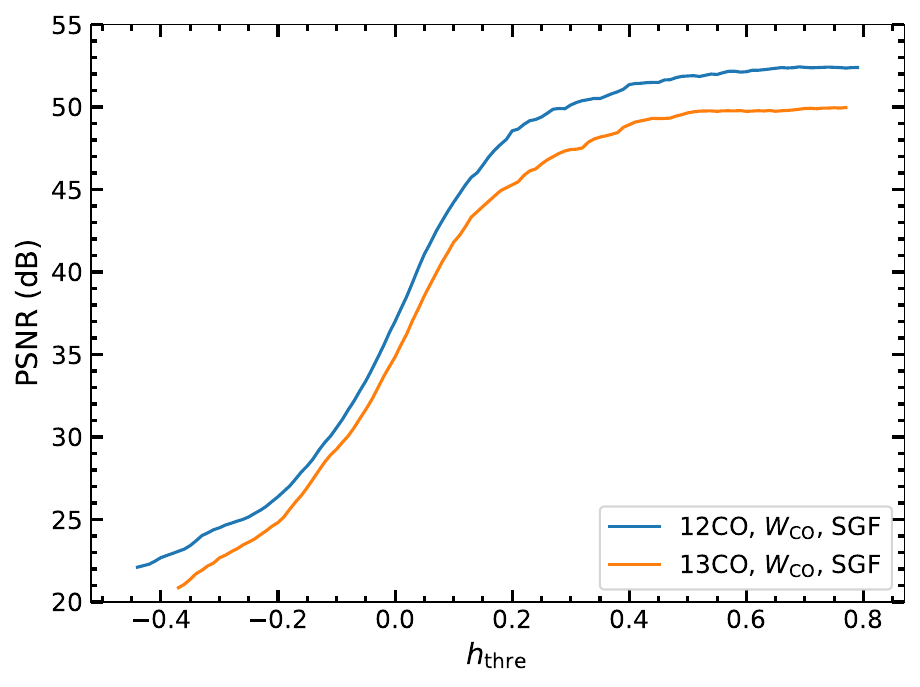}
    \caption{
    Reconstruction performance under different threshold values $h_\mathrm{thre}$, quantified using the peak signal-to-noise ratio (PSNR, see Eq.~(\ref{eq:psnr})).
    }
    \label{fig:recon_curve}
\end{figure}

\begin{figure*}[t!]
    \centering
    \includegraphics[width=0.45\linewidth]{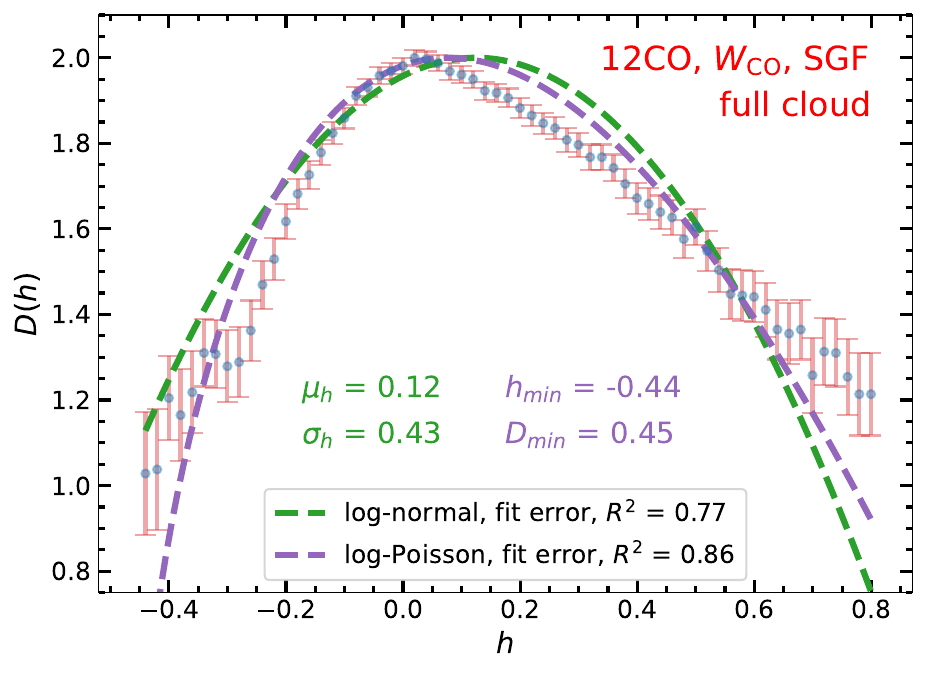}
    \includegraphics[width=0.45\linewidth]{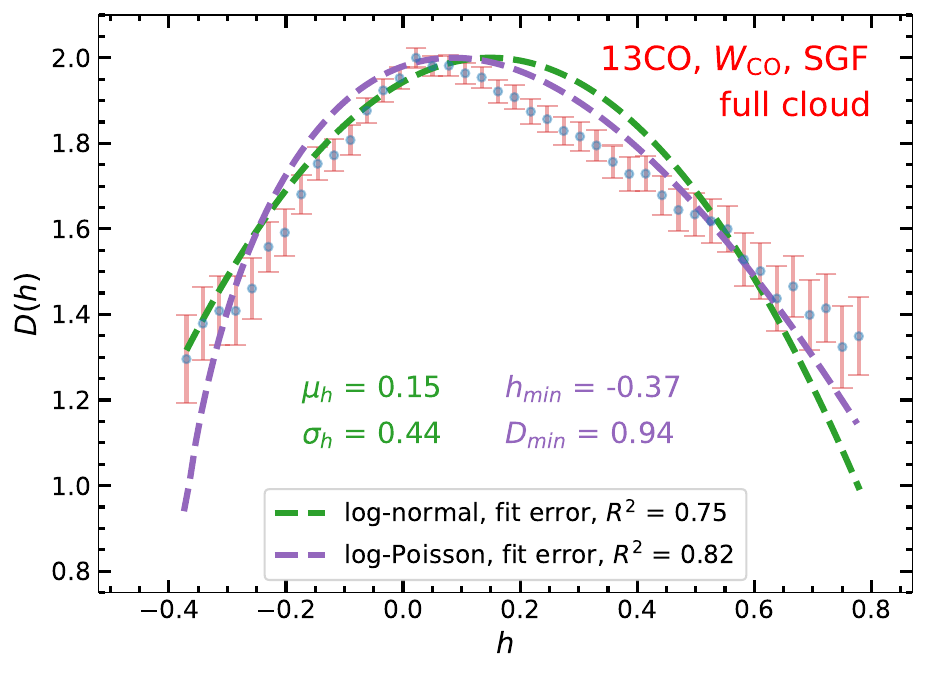}
    \caption{
    Singularity spectra $D(h)$ derived from the full cloud $W_\mathrm{CO}$ map, with error bars and corresponding model fits. The spectra are characterized using two theoretical formulations, namely the log-normal (see Eq.~(\ref{eq:log_normal})) and log-Poisson (see Eq.~(\ref{eq:log_Poisson})) models, for which $R^2$ values are reported. In addition, key multifractal parameters are provided, including the mean $\mu_h$ and standard deviation $\sigma_h$ of the singularity exponent, as well as the minimum singularity exponent $h_\mathrm{min}$ and its associated fractal dimension $D_\mathrm{min}$.
    }
    \label{fig:spectra_m0_full_cloud}
\end{figure*}

To further evaluate the physical relevance of the MMA framework, we compared the singularity exponent map $h(\mathbf{x})$ with the reconstruction map derived from the most singular components (MSCs), as proposed by \citet{2002ITIP...11..345T}. In this approach, regions with small singularity exponents are first identified by applying a threshold $h_\mathrm{thre}$, defined as
\begin{equation}\label{eq:msc}
	\mathcal{F}_\infty = \{ \mathbf{x} \mid h(\mathbf{x}) < h_\mathrm{thre} \}.
\end{equation}
These locations define the MSCs of the field. A constrained gradient field is then constructed from $\mathcal{F}_\infty$, which is subsequently used to reconstruct the original signal in Fourier space. The reconstructed map directly reflects the amount of structural information encoded in the singularity exponents and indirectly quantifies the dynamical significance of the extracted structures \citep{2008JPhA...41a5501T}. In this study, the reconstruction quality was quantified using the peak signal-to-noise ratio (PSNR), defined as
\begin{equation}\label{eq:psnr}
    \mathrm{PSNR} = 10 \cdot \log_{10} \left( \frac{N \cdot \mathrm{range}(s)}{\| s - u \|_2^2} \right),
\end{equation}
where $N$ denotes the number of pixels, $\mathrm{range}(s)$ represents the dynamic range of the original image $s$, and $u$ corresponds to the reconstructed image.

For the integrated intensity maps of different tracers, the peak position of the singularity spectrum, $h_{\mathrm{peak}} \approx 0.03$ for both species, was adopted as the threshold $h_{\mathrm{thre}}$. This threshold was subsequently applied to the singularity exponent field $h(\mathbf{x})$, derived via the LCSM method, to perform the reconstruction. For $^{12}$CO, this process identified an MSC fraction of 34.33\%, yielding a reconstruction quality with a PSNR of 38.53~dB. Similarly, for $^{13}$CO, an MSC fraction of 29.76\% was obtained, achieving a reconstruction quality of $\mathrm{PSNR} = 37.08$~dB.

We investigated two subregions along the main ridge of L291 based on the $^{12}$CO $W_\mathrm{CO}$ map. The corresponding raw, reconstructed, and residual maps are shown in Fig.~\ref{fig:recon_comparison}. The spatial distribution of MSCs indicates that they are primarily concentrated in regions of high-intensity and strong intensity variations. The eastern subregion (top row) exhibits relatively high integrated intensity. By setting the threshold to $h_\mathrm{thre} = -0.06$, the fraction of MSCs is determined to be 31.40\%, yielding a reconstruction metric of 34.12~dB. In contrast, the western subregion is characterized by moderately high overall intensity with embedded low-intensity structures. To achieve a comparable MSC fraction 30.27\%, the threshold must be adjusted to $h_\mathrm{thre} = 0.15$, resulting in a reconstruction metric of 31.45~dB. We further evaluated the effect of the threshold parameter $h_\mathrm{thre}$ on reconstruction performance over a range of values, as illustrated in Fig.~\ref{fig:recon_curve}. Both tracers exhibit reliable reconstruction performance, with the $^{12}$CO $W_\mathrm{CO}$ map achieving a PSNR above 48~dB.

Overall, our analysis indicates that the projected $W_\mathrm{CO}$ maps of both $^{12}$CO and $^{13}$CO exhibit clear local scaling behavior and scale invariance, providing evidence for the presence of multifractality in the data. The reconstruction analysis further demonstrates that the derived singularity exponent maps $h(\mathbf{x})$, together with the extracted MSCs, encode representative and multiscale structural information of the cloud.

\begin{figure*}[ht!]
    \centering
    \includegraphics[width=0.48\linewidth]{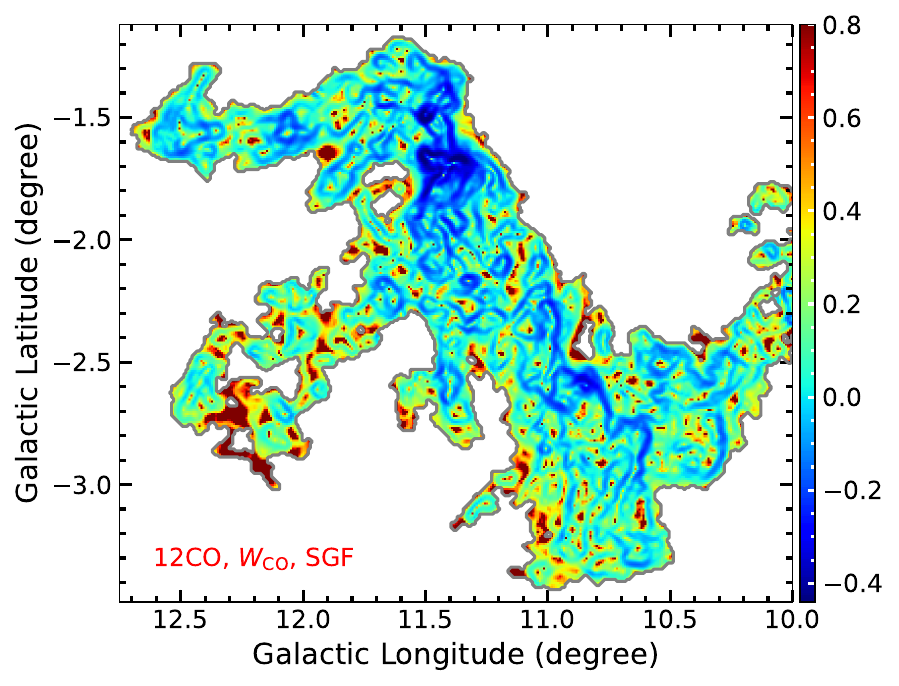}
    \includegraphics[width=0.48\linewidth]{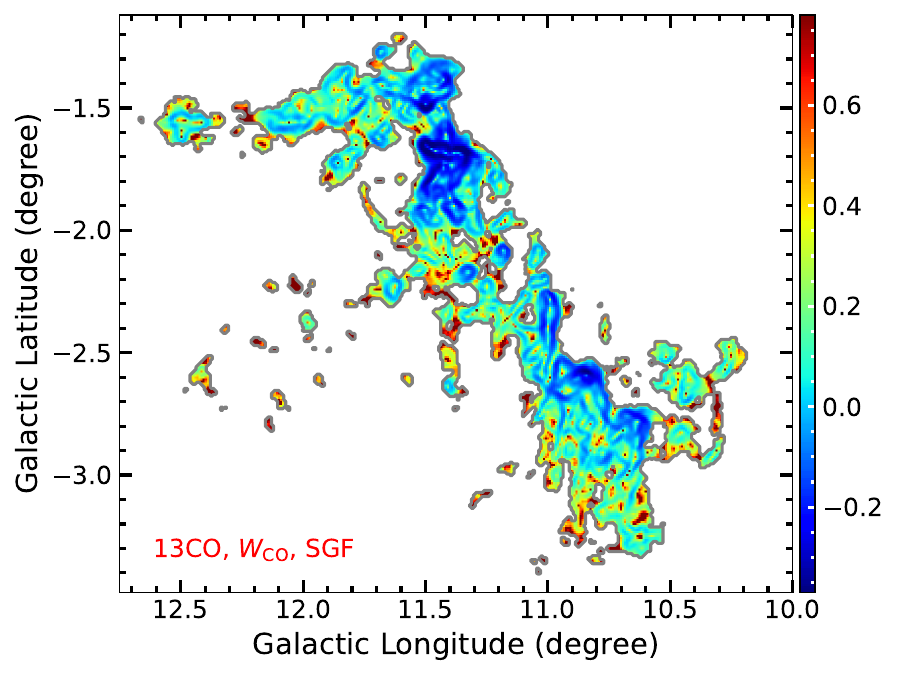}
    \caption{
    Singularity exponent maps $h(\mathbf{x})$ derived from the $W_\mathrm{CO}$ maps using the LCSM method. The spatial extent of the L291 molecular cloud is indicated by the gray contour.
    }
    \label{fig:sgf_hx}
\end{figure*}

\begin{figure*}[t!]
    \centering
    \includegraphics[width=0.45\linewidth]{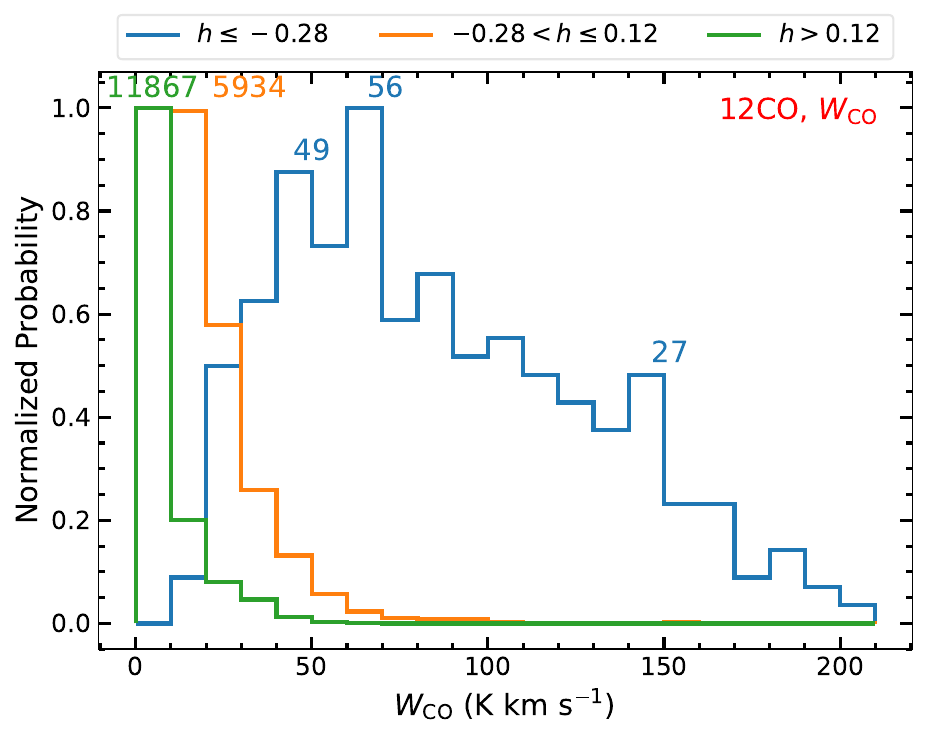}
    \includegraphics[width=0.45\linewidth]{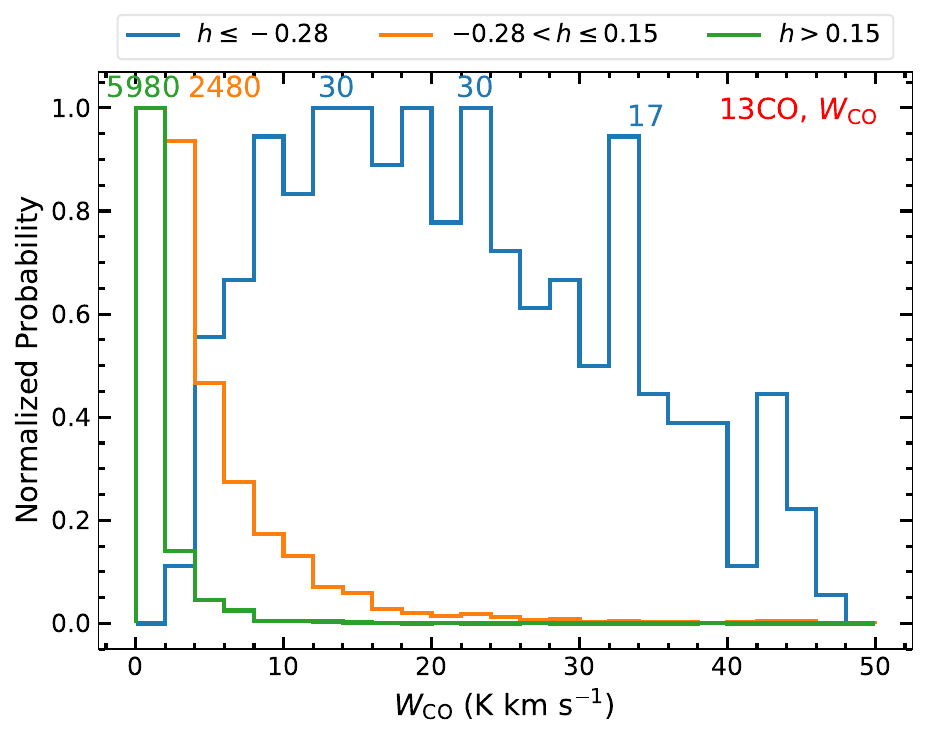}
    \caption{
    Normalized probability density functions of $W_\mathrm{CO}$ for three intervals of the singularity exponent $h$, derived from the $^{12}$CO (\textit{left}) and $^{13}$CO (\textit{right}) data. The three $h$-intervals are defined based on a localized enhancement in the $^{12}$CO singularity spectrum $D(h)$ around $h \approx -0.28$ (see Fig.~\ref{fig:spectra_m0_full_cloud}), as well as constraints from log-normal fitting parameters $\mu_h$ (0.12 for $^{12}$CO and 0.15 for $^{13}$CO). The distributions reveal a systematic trend in which lower values of $h$ are associated with progressively higher CO integrated intensities. The marked peaks correspond to the local maxima of the distributions.
    }
    \label{fig:hist_m0}
\end{figure*}

\section{Multifractal properties of the integrated intensity maps}
\label{sec:exp_m0_2}

\subsection{Global singularity exponent and spectrum}

After constructing masks based on thresholding ($2 \sigma_\mathrm{rms}$ for $^{12}$CO and $3 \sigma_\mathrm{rms}$ for $^{13}$CO), we applied the LCSM method to the integrated intensity maps $W_\mathrm{CO}$ to derive the global singularity exponent maps $h(\mathbf{x})$ and the corresponding singularity spectra $D(h)$ with associated uncertainties. Quantitative multifractal parameters were then extracted from $D(h)$ and fitted using both log-normal and log-Poisson models. In a $d$-dimensional embedding space, the log-normal process \citep{1962JFM....13...82K, 2021A&A...649A..33Y} is defined as:
\begin{equation}\label{eq:log_normal}
    D(h) = d - \frac{1}{2} \left( \frac{h - \mu_h}{\sigma_h} \right)^2,
\end{equation}
where $\mu_h$ and $\sigma_h$ denote the mean and standard deviation of the singularity exponents. The log-Poisson process \citep{1994PhRvL..72..336S, 1995PhRvL..74..262S, 2021A&A...649A..33Y} is expressed as:
\begin{equation}\label{eq:log_Poisson}
    D(h) = D_\mathrm{min} + (d - D_\mathrm{min})~\omega(h)~(1 - \log \omega(h)),
\end{equation}
with $\omega(h) = \frac{h - h_\mathrm{min}}{(d - D_\mathrm{min})(-\log \beta)}$, $\beta = 1 + \frac{h_\mathrm{min}}{d - D_\mathrm{min}}$, where $h_\mathrm{min}$ and $D_\mathrm{min}$ are the minimum singularity exponent and its corresponding fractal dimension. Model fitting quality was quantified using the uncertainty-weighted coefficient of determination $R^2$, as illustrated in Eq.~(\ref{eq:r2}).

Fig.~\ref{fig:spectra_m0_full_cloud} presents the global singularity spectra $D(h)$ with error bars, where multifractal parameters derived from the two models are color-coded. Comparison of the spectra reveals that $^{13}$CO exhibits higher $D(h)$ values on the left side of the spectrum. Quantitative analysis shows that $^{12}$CO has smaller $h_\mathrm{min} = -0.44$ and $D_\mathrm{min} = 0.45$, compared to $^{13}$CO with $h_\mathrm{min} = -0.37$ and $D_\mathrm{min} = 0.94$. Parameters obtained from the log-normal model are similar for both tracers, with $\mu_h \approx 0.14$ and $\sigma_h \approx 0.44$. Although both spectra display significant asymmetry, which favors a log-Poisson description, the fitting remains limited, with $R^2$ values of 0.86 for $^{12}$CO and 0.82 for $^{13}$CO.

Beyond the multifractal parameters, the $^{12}$CO spectrum exhibits a distinct local deviation near $h \approx -0.28$ on the left side, indicating a slight enhancement relative to the overall decreasing trend (Fig.~\ref{fig:spectra_m0_full_cloud}, left panel). To investigate the spatial origin of this feature, we mapped it onto the singularity exponent distribution $h(\mathbf{x})$. As shown in Fig.~\ref{fig:sgf_hx}, high-singularity regions in both tracers predominantly coincide with high-intensity regions of the molecular cloud, showing good spatial correspondence with bright structures in the $W_\mathrm{CO}$ maps. This consistency suggests that the left-side spectral features likely reflect intrinsic physical structures rather than noise or numerical artifacts.

To further examine the statistical properties of different singularity exponents, pixels were classified into three groups based on $h = -0.28$ and the respective log-normal fitting parameters $\mu_h$. The resulting normalized probability distributions are shown in Fig.~\ref{fig:hist_m0}. These results indicate a systematic correlation between $W_\mathrm{CO}$ and singularity strength: regions with higher singularity tend to exhibit stronger emission. For the two tracers, the average intensities of high-singularity regions are $86.44~\mathrm{K~km~s^{-1}}$ for $^{12}$CO and $21.61~\mathrm{K~km~s^{-1}}$ for $^{13}$CO, although these regions occupy less than 2\% of the total. This trend further supports the association between singularity spectra $D(h)$ and the physical properties of the molecular cloud.

\subsection{Regional variation of multifractal properties}

\begin{figure}[t!]
    \centering
    \includegraphics[width=0.98\linewidth]{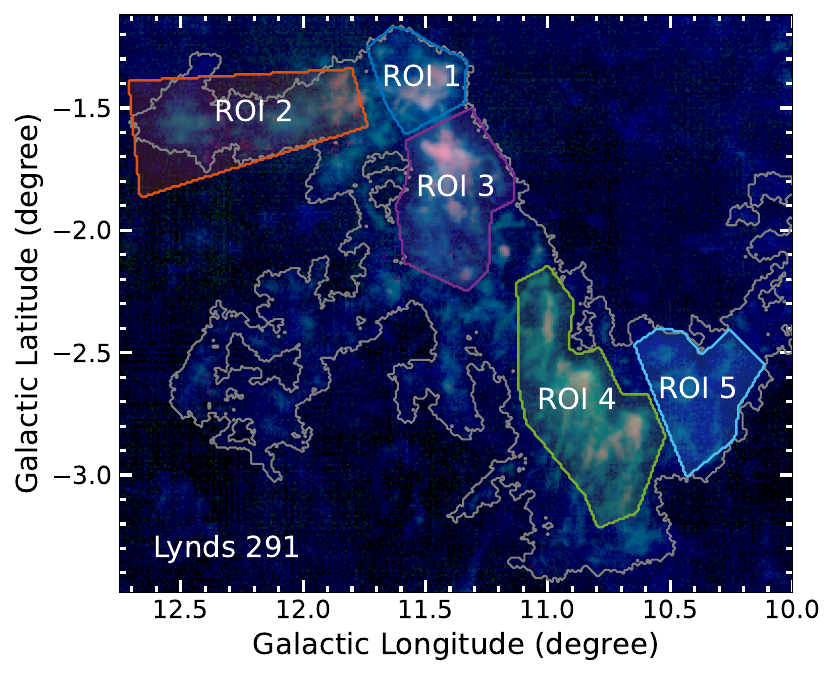}
    \caption{
    Spatial extents of the five selected ROIs used in the analysis, overlaid on the $W_\mathrm{CO}$ map. The ROIs are defined on the integrated map to sample distinct physical environments within the molecular cloud, ranging from bright, compact emission clumps to faint, diffuse regions.
    }
    \label{fig:roi_mask}
\end{figure}

\begin{figure*}[t!]
    \centering
    \includegraphics[width=0.4\linewidth]{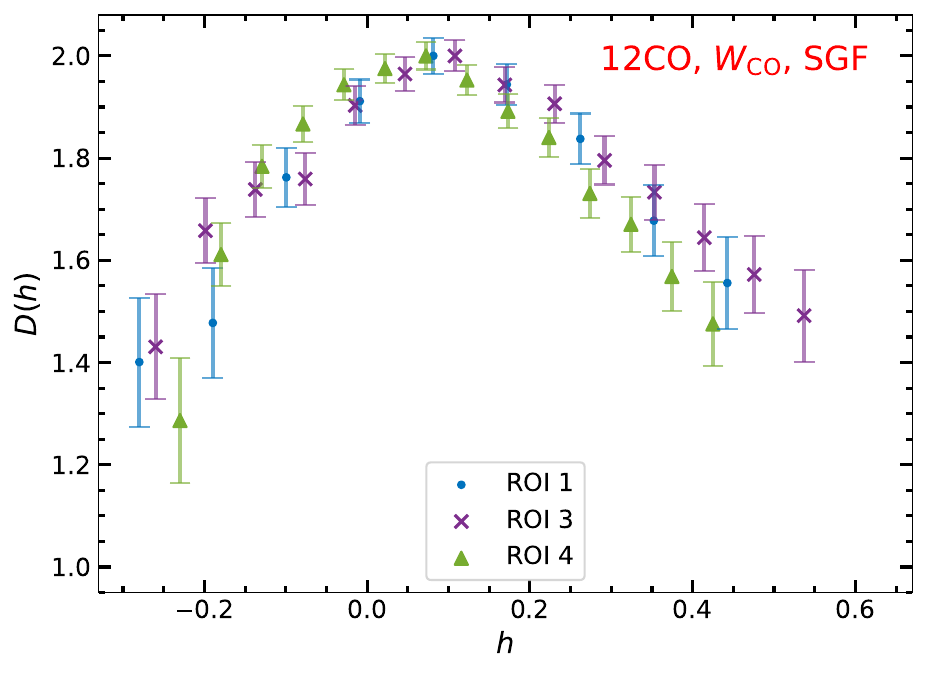}
    \includegraphics[width=0.4\linewidth]{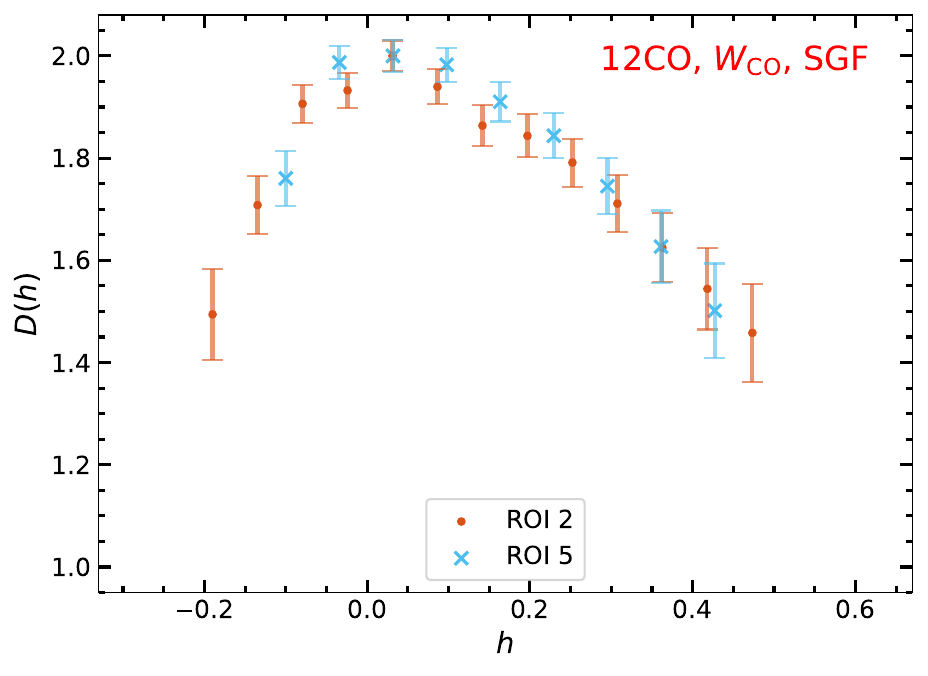}
    \includegraphics[width=0.4\linewidth]{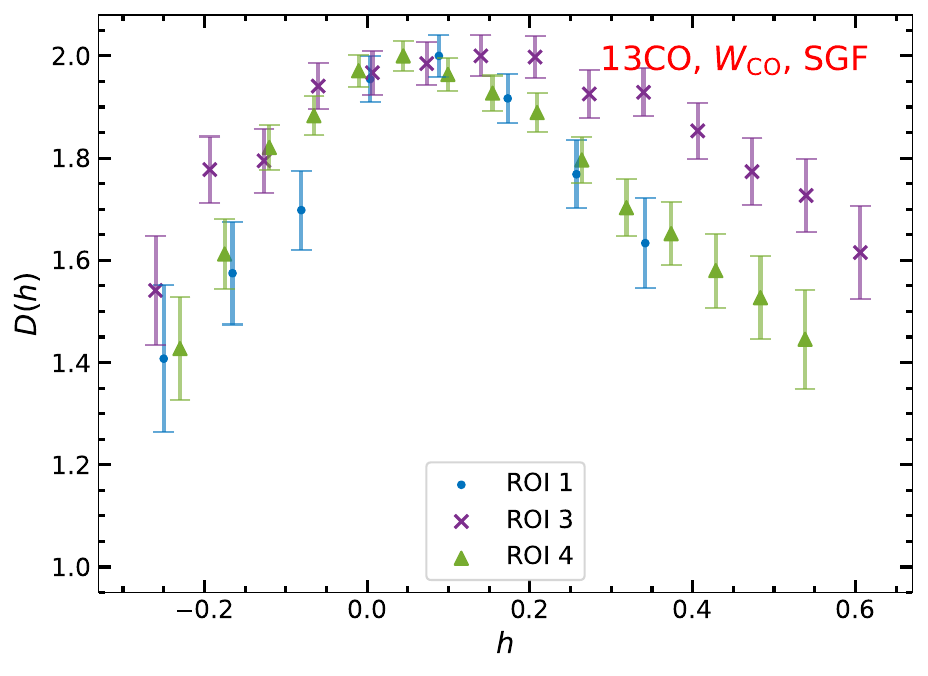}
    \includegraphics[width=0.4\linewidth]{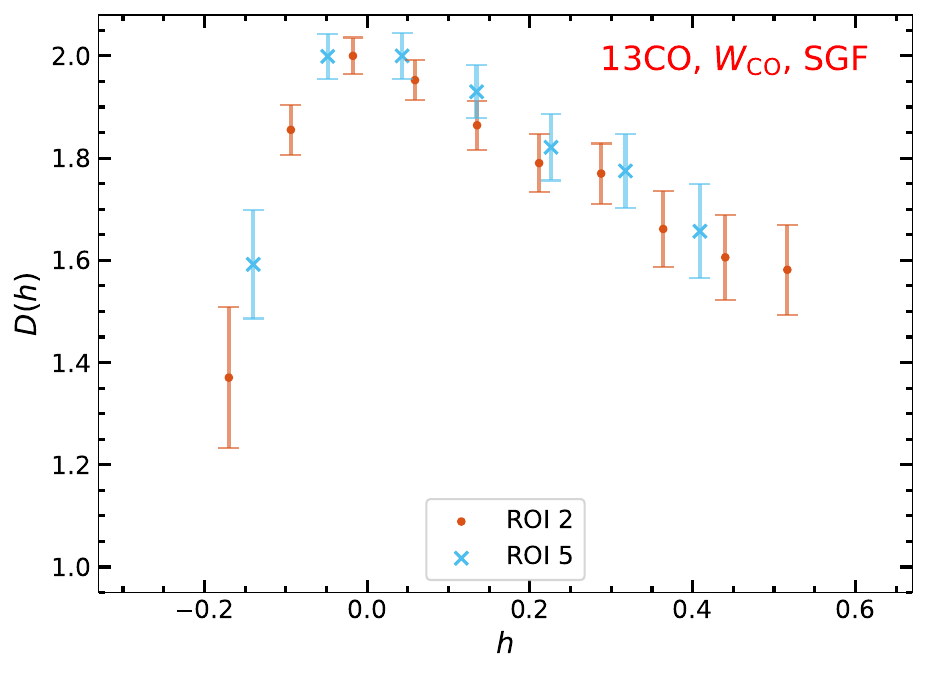}
    \caption{
    Comparison of the singularity spectra $D(h)$ with error bars for subregions of the $W_\mathrm{CO}$ map. The left column presents ROIs~1, 3, and 4, which correspond to relatively dense, high-intensity subregions, whereas the right column shows ROIs~2 and 5, representing more diffuse, low-intensity subregions.
    }
    \label{fig:spectra_m0}
\end{figure*}

\begin{table*}[t!]
	\centering
    \caption{
    Statistical properties and multifractal parameters of the selected ROIs in the $W_\mathrm{CO}$ map.
    }
    \label{table:roi_2d}
    \renewcommand{\arraystretch}{1.2}
	\begin{tabular}{ccccccccccc}
		\hline\hline
    		\multirow{2}{*}{Tracers} & \multirow{2}{*}{ROI} & $\langle W_\mathrm{CO} \rangle $ & std($W_\mathrm{CO}$) & max($W_\mathrm{CO}$) 
            & \multicolumn{3}{c}{log-normal}
            & \multicolumn{3}{c}{log-Poisson} \\
            & & ($\mathrm{K\,km\,s^{-1}}$) & ($\mathrm{K\,km\,s^{-1}}$) & ($\mathrm{K\,km\,s^{-1}}$) 
            & $\mu_h$ & $\sigma_h$ & $R^2$ 
            & $h_\mathrm{min}$ & $D_\mathrm{min}$ & $R^2$ \\
		\hline
            \multirow{5}{*}{$^{12}$CO}
            & 1 & 25.08 & 21.15 & 160.21 & 0.11 & 0.32 & 0.92 & -0.28 & 1.12 & 0.76 \\
            & 2 & 14.00 & 10.22 &  54.92 & 0.08 & 0.32 & 0.73 & -0.19 & 1.44 & 0.88 \\
            & 3 & 34.21 & 36.11 & 206.21 & 0.12 & 0.36 & 0.87 & -0.26 & 1.27 & 0.82 \\
            & 4 & 24.77 & 14.43 & 109.13 & 0.08 & 0.30 & 0.92 & -0.23 & 1.20 & 0.97 \\
            & 5 & 19.59 &  9.28 &  40.00 & 0.07 & 0.33 & 0.88 & -0.10 & 1.79 & 0.99 \\
		\hline
            \multirow{5}{*}{$^{13}$CO}
            & 1 & 5.39 & 5.24 & 34.66 & 0.09 & 0.28 & 0.90 & -0.25 & 1.14 & 0.72 \\
            & 2 & 2.23 & 1.90 &  8.35 & 0.08 & 0.39 & 0.44 & -0.17 & 1.59 & 0.70 \\
            & 3 & 6.81 & 9.49 & 51.15 & 0.15 & 0.49 & 0.93 & -0.26 & 1.49 & 0.95 \\
            & 4 & 4.63 & 4.39 & 35.64 & 0.10 & 0.36 & 0.82 & -0.23 & 1.33 & 0.93 \\
            & 5 & 1.30 & 1.02 &  5.64 & 0.07 & 0.36 & 0.65 & -0.14 & 1.68 & 0.87 \\
		\hline\hline
	\end{tabular}

    \tablefoot{
    The spatial locations of the ROIs are shown in Fig.~\ref{fig:roi_mask}. The listed statistical properties include the mean, standard deviation, and maximum value of the integrated intensity. In addition, multifractal parameters obtained from two model fits are provided: $\mu_h$ and $\sigma_h$ derived from the log-normal model (see Eq.~(\ref{eq:log_normal})), and $h_\mathrm{min}$ and $D_\mathrm{min}$ derived from the log-Poisson model (see Eq.~(\ref{eq:log_Poisson})). The $R^2$ values for each model are also reported.
    }
\end{table*}

To investigate the spatial variations of turbulence intermittency and scaling behavior within the molecular cloud, we applied the LCSM method to five representative regions of interest (ROIs). The spatial extents of these ROIs are indicated in Fig.~\ref{fig:roi_mask}, and their statistical properties are summarized in Table~\ref{table:roi_2d}. Among these subregions, ROI~1, 3, and~4 correspond to relatively dense and dynamically active portions along the main ridge, whereas ROI~2 and~5 represent more diffuse regions at the cloud's eastern and western peripheries. The highest molecular intensity occurs in ROI~3, with mean values of $34.21~\mathrm{K~km~s^{-1}}$ for $^{12}$CO and $6.81~\mathrm{K~km~s^{-1}}$ for $^{13}$CO. In addition, a qualitative structural trend can be identified among ROI~1, 3, and~4. From ROI~1 to ROI~4, the spatial extent of the regions increases, accompanied by a progressive shift in emission characteristics: the intensity distribution transitions from being dominated by concentrated high-intensity to a more diffuse and spatially uniform configuration, indicating an increasing contribution from low-intensity components.

The singularity spectra $D(h)$ for the ROIs are compared in Fig.~\ref{fig:spectra_m0}. As with the full cloud, the multifractal parameters derived from two model fits are summarized in Table~\ref{table:roi_2d}, with fitting details provided in Appendix~\ref{app:spectra}.

\begin{figure*}[t!]
    \centering
    \includegraphics[height=5.32cm]{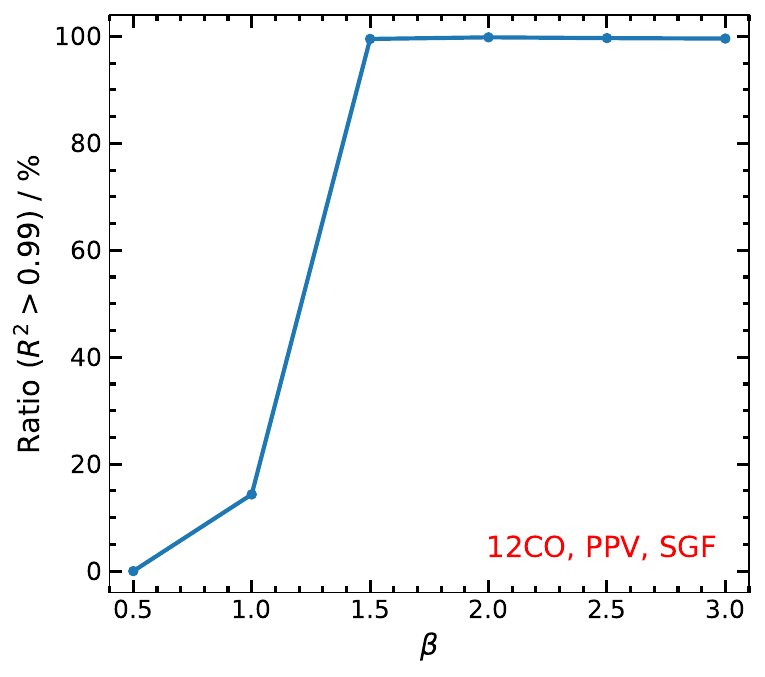}
    \includegraphics[height=5.32cm]{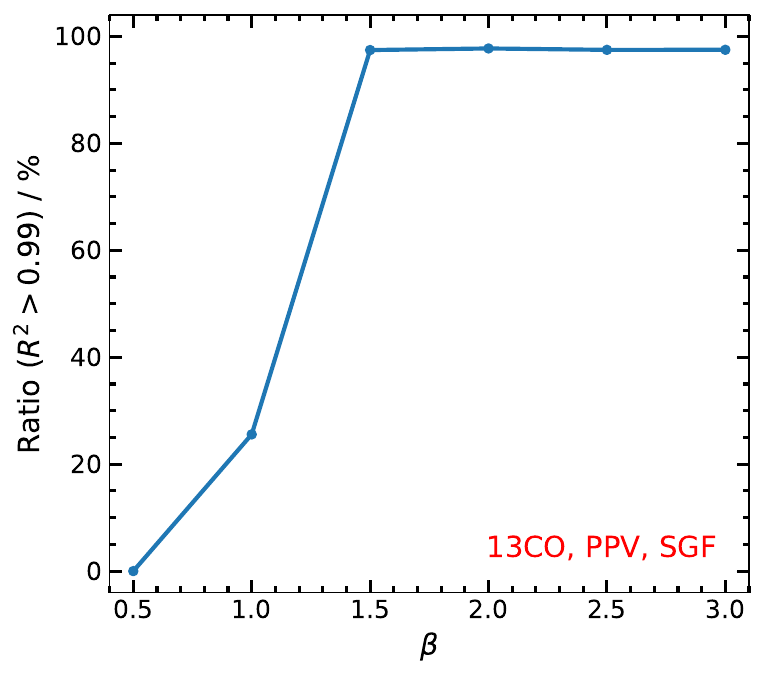}
    \includegraphics[width=0.4\linewidth]{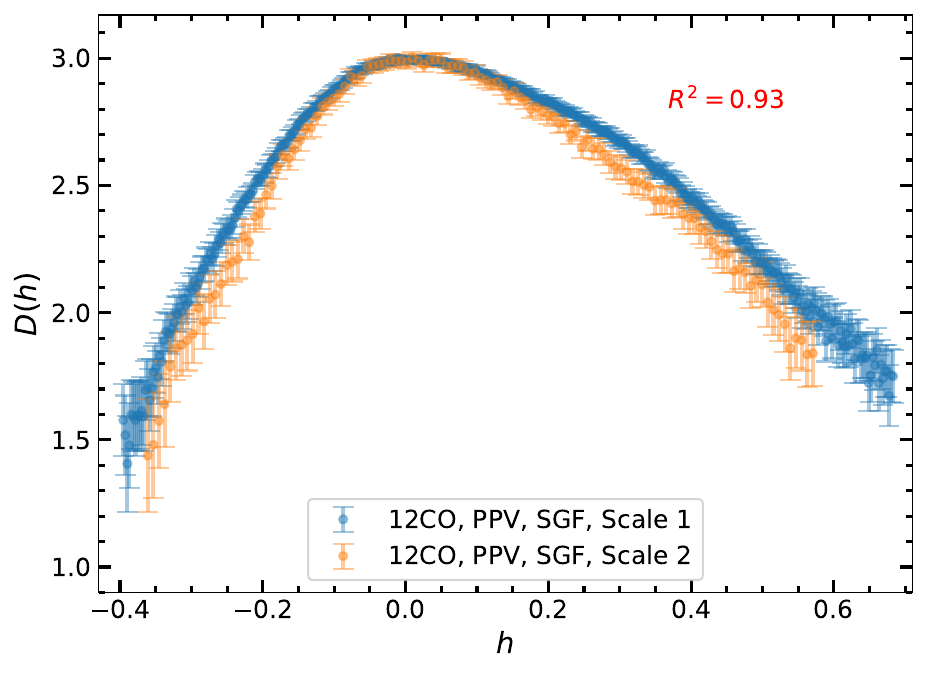}
    \includegraphics[width=0.4\linewidth]{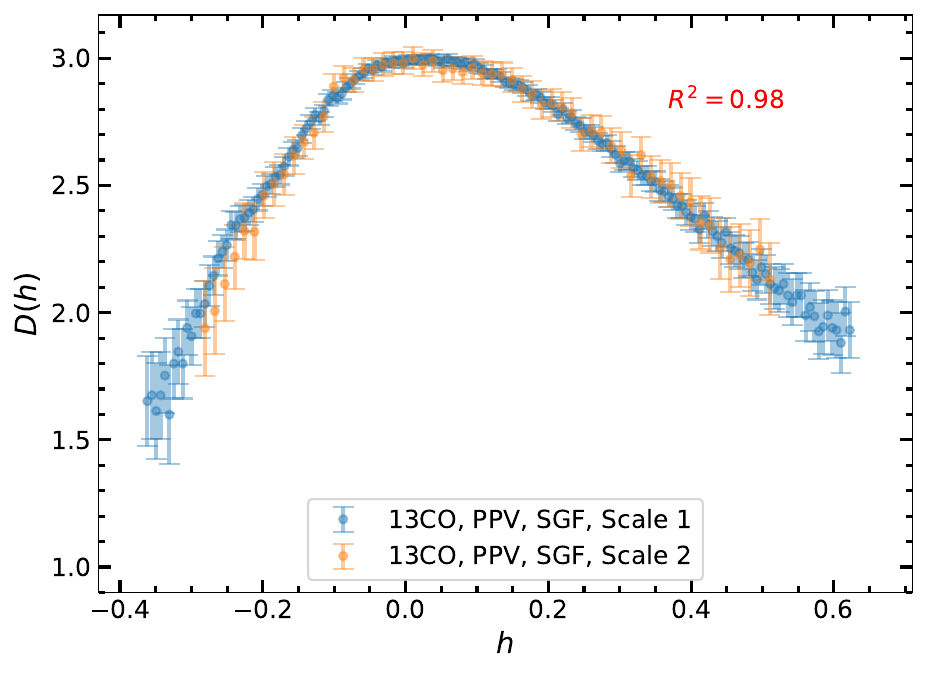}
    \caption{
    Results of the test for local scaling behavior and scale invariance of the SGF-processed $^{12}$CO (\textit{left}) and $^{13}$CO (\textit{right}) PPV cubes. \textit{Top}: Local scaling verification using the GMWP method with a $\beta$-Lorentz wavelet. The optimal scaling consistency occurs at $\beta = 2.0$, reaching 99.82\% and 97.74\% for $^{12}$CO and $^{13}$CO, respectively. \textit{Bottom}: Scale invariance test comparing the original data with a 0.5$\times$ downsampled version, yielding $R^2=0.93$ and $R^2=0.98$, respectively.
    }
    \label{fig:ppv_local_scaling_and_scale_invariance}
\end{figure*}

Comparative analysis of the singularity spectra $D(h)$ and their correlation with intensity statistics reveals distinct structural and hierarchical statistical structure within the molecular cloud, which can be summarized as follows:

\begin{enumerate}
    \item The singularity spectra $D(h)$ of the high-intensity subregions exhibit a more symmetric shape, as shown in the left panels of Fig.~\ref{fig:spectra_m0}. Compared to the low-intensity regions, the log-normal model provides a better fit in these subregions, with $R^2$ values ranging from 0.82 to 0.93. For ROI~4, the log-normal fitting yields $R^2 = 0.92$ and $R^2 = 0.82$, respectively. Although these values remain lower than those of the log-Poisson model, they are still higher than those obtained for ROI~2 and ROI~5. In addition, ROI~3 exhibits relatively large multifractal parameters, with $\mu_h = 0.15$ and $\sigma_h = 0.49$ in the $^{13}$CO data. For the log-Poisson model, ROI~3 corresponds to $h_\mathrm{min} = -0.26$ and $D_\mathrm{min} = 1.49$.

    \item Low-intensity subregions exhibit pronounced asymmetry in $D(h)$, with the left branch of the spectrum contracted, as shown in the right panels of Fig.~\ref{fig:spectra_m0}. The log-Poisson model provides a better representation for these regions, consistent with the trend reported by \citet{2021A&A...649A..33Y} and \citet{2024A&A...688A..91R}. These regions are characterized by larger $h_\mathrm{min}$ and $D_\mathrm{min}$. In the $^{13}$CO data, ROI~5 corresponds to $h_\mathrm{min} = -0.14$ and $D_\mathrm{min} = 1.68$. The log-normal model achieves lower fitting performance across these regions.

    \item Systematic differences are also observed between molecular tracers. Overall, the $D(h)$ spectra for $^{13}$CO show greater dispersion among ROIs, with wider ranges in multifractal parameters. Additionally, $^{13}$CO spectra exhibit larger average values of $\sigma_h$ and $D_\mathrm{min}$ (0.36 and 1.45, respectively) compared to $^{12}$CO (0.33 and 1.36).
    
\end{enumerate}

\section{Multifractal results of the PPV cube}
\label{sec:exp_ppv}

\subsection{Data preprocessing and multifractality assessment}

It is important to note that the PPV cube does not strictly satisfy the isotropy assumption required by MMA. This is because the velocity axis represents the Doppler velocity rather than a true spatial coordinate. To account for this intrinsic anisotropy, we introduce a rescaling along the velocity dimension such that the effective scale along the velocity axis becomes comparable to those along the spatial directions. Mathematically, this modification is expressed as 
\begin{equation}
    T_\mathrm{MB} (l, b, v) \rightarrow T_\mathrm{MB} \left(l, b, \frac{1}{\alpha}v \right),
\end{equation}
where $\alpha$ denotes the anisotropy correction factor applied to the velocity dimension. This formulation ensures that the convolution effectively captures the anisotropic characteristics along the velocity axis. For the L291 cloud at a distance of 1.3 kpc, the pixel resolution of MWISP data in $l,b,v$ yields $\alpha \approx 0.89$, in line with a velocity gradient of $\sim1\mathrm{km\,s^{-1}\,pc^{-1}}$ predicted by Larson's first relation for molecular clouds. 

\begin{figure*}[t!]
    \centering
    \includegraphics[width=0.32\linewidth]{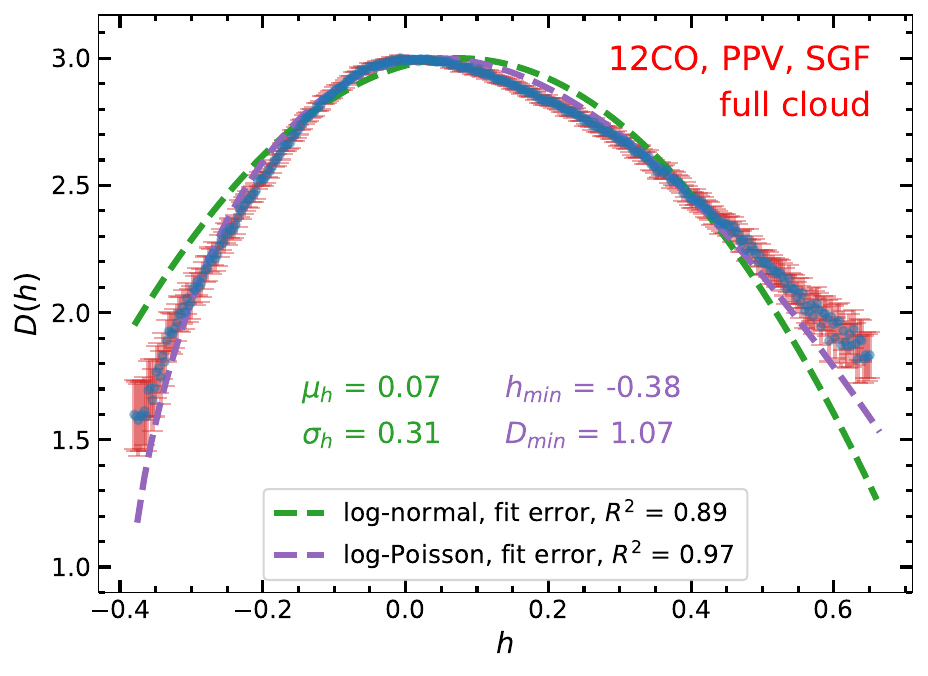}
    \includegraphics[width=0.32\linewidth]{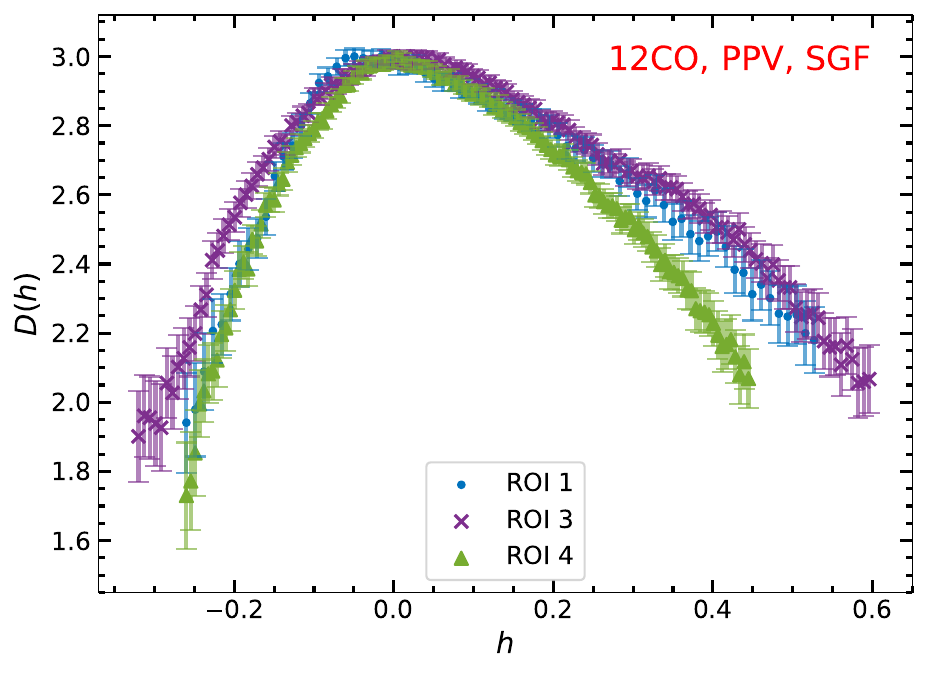}
    \includegraphics[width=0.32\linewidth]{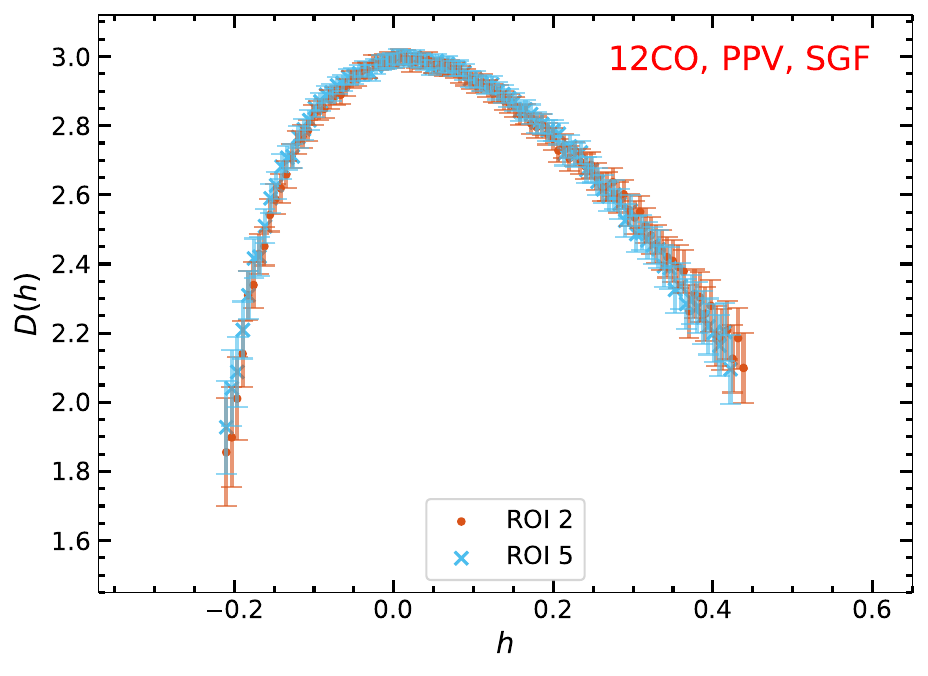}
    \includegraphics[width=0.32\linewidth]{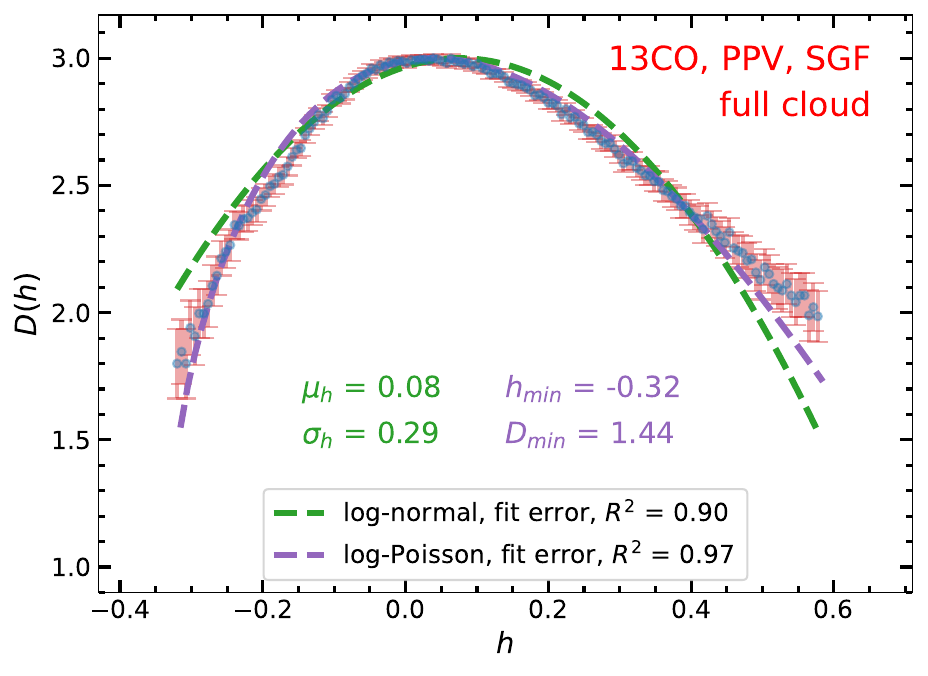}
    \includegraphics[width=0.32\linewidth]{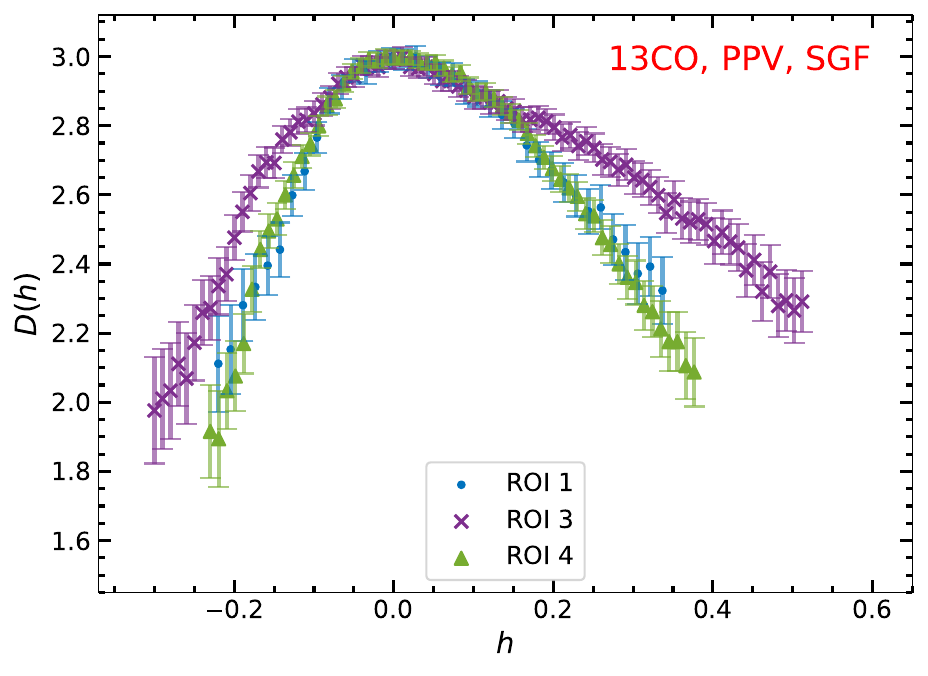}
    \includegraphics[width=0.32\linewidth]{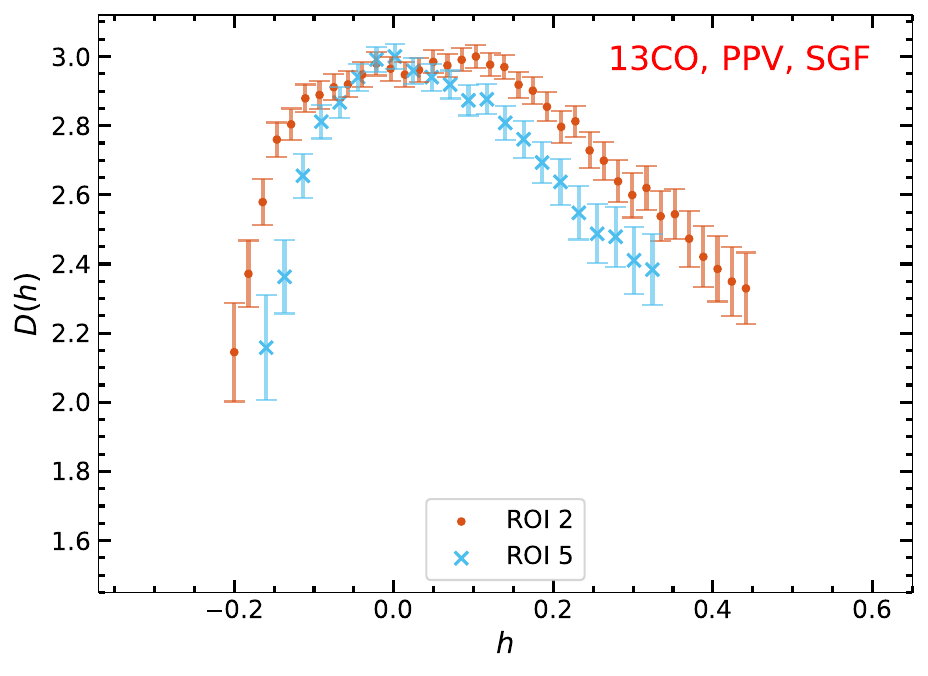}
    \caption{
    Singularity spectra $D(h)$ with error bars for the full cloud (\textit{left}) and for the selected ROIs (\textit{middle} and \textit{right}) derived from the PPV cube. The left column additionally includes the corresponding model fits, consistent with the presentation in Fig.~\ref{fig:spectra_m0_full_cloud}. The ROI classifications in the middle and right columns follow the same grouping scheme as adopted in Fig.~\ref{fig:spectra_m0}.
    }
    \label{fig:spectra_ppv}
\end{figure*}

\begin{table*}[t!]
	\centering
    \caption{
    Statistical properties and multifractal parameters of the selected ROIs derived from the PPV cube.
    }
    \label{table:ppv_roi}
    \renewcommand{\arraystretch}{1.2}
	\begin{tabular}{ccccccccccc}
		\hline\hline
    		\multirow{2}{*}{Tracers} & \multirow{2}{*}{ROI} & $\langle T_\mathrm{MB} \rangle $ & std($T_\mathrm{MB}$) & max($T_\mathrm{MB}$) 
            & \multicolumn{3}{c}{log-normal}
            & \multicolumn{3}{c}{log-Poisson} \\
            & & ($\mathrm{K}$) & ($\mathrm{K}$) & ($\mathrm{K}$) 
            & $\mu_h$ & $\sigma_h$ & $R^2$ 
            & $h_\mathrm{min}$ & $D_\mathrm{min}$ & $R^2$ \\
		\hline
            \multirow{5}{*}{$^{12}$CO}
            & 1 & 10.05 & 6.17 & 32.13 & 0.06 & 0.31 & 0.73 & -0.26 & 1.90 & 0.88 \\
            & 2 &  5.49 & 3.42 & 14.74 & 0.06 & 0.25 & 0.87 & -0.21 & 2.04 & 0.97 \\
            & 3 & 11.49 & 8.06 & 55.01 & 0.08 & 0.32 & 0.83 & -0.32 & 1.62 & 0.94 \\
            & 4 &  9.49 & 4.11 & 25.52 & 0.05 & 0.25 & 0.85 & -0.26 & 1.56 & 0.95 \\
            & 5 &  6.77 & 2.76 & 14.77 & 0.05 & 0.25 & 0.91 & -0.21 & 2.02 & 0.99 \\
		\hline
            \multirow{5}{*}{$^{13}$CO}
            & 1 &  3.71 & 2.48 & 11.97 & 0.04 & 0.21 & 0.87 & -0.22 & 1.71 & 0.93 \\
            & 2 &  2.05 & 1.39 &  6.77 & 0.06 & 0.29 & 0.89 & -0.20 & 2.28 & 0.96 \\
            & 3 &  3.72 & 3.39 & 23.00 & 0.07 & 0.30 & 0.76 & -0.30 & 1.67 & 0.88 \\
            & 4 &  3.17 & 2.03 & 15.53 & 0.04 & 0.21 & 0.92 & -0.23 & 1.57 & 0.99 \\
            & 5 &  1.54 & 0.72 &  4.42 & 0.04 & 0.21 & 0.78 & -0.16 & 2.20 & 0.93 \\
		\hline\hline
	\end{tabular}
    \tablefoot{
    The column definitions are the same as in Table~\ref{table:roi_2d}, but computed from the PPV data.
    }
\end{table*}

Prior to the multifractal analysis, we applied SGF directly to the 3D PPV cubes without median filtering. The GMWP method, based on the $\beta$-Lorentzian wavelet, was then used to assess local scaling behavior. We adopted the multidimensional LCSM method developed by \citet{2013IJCMB..90.1693P} to calculate the singularity exponents $h({\bf x})$, as detailed in Appendix~\ref{app:lcsm}. For the 3D PPV data, we set $d = 3$, corresponding to a seven-voxel neighborhood comprising the central voxel and its six nearest neighbors along the three coordinate axes. The resulting 3D singularity exponent field was then used to estimate the singularity spectrum $D(h)$ using Eq.~(\ref{eq:Dh}), with the embedding dimension set to $d = 3$. The analyzed data points were selected using the same masking strategy adopted for the $W_\mathrm{CO}$ map. The corresponding results are shown in Fig.~\ref{fig:ppv_local_scaling_and_scale_invariance}.

As shown in the upper panels of Fig.~\ref{fig:ppv_local_scaling_and_scale_invariance}, more than 95\% of the voxels in both $^{12}$CO and $^{13}$CO datasets satisfy the local scaling criterion $R^2 > 0.99$ at $\beta = 1.5$. The fraction reaches its maximum at $\beta = 2.0$, with 99.82\% for $^{12}$CO and 97.74\% for $^{13}$CO. The scale invariance test was further conducted on both the original resolution data and a 0.5$\times$ downsampled version. As illustrated in the lower panels of Fig.~~\ref{fig:ppv_local_scaling_and_scale_invariance}, the $^{12}$CO dataset achieves $R^2 = 0.93$, while the $^{13}$CO dataset exhibits a higher value of $R^2 = 0.98$. These results collectively confirm that the PPV cubes satisfy the fundamental assumptions required for multifractal analysis, thereby supporting the validity of the MMA framework in the PPV domain.

\subsection{Global and regional multifractal characteristics}

We derived the global singularity spectra $D(h)$ for the entire L291 cloud from the PPV cubes of $^{12}$CO and $^{13}$CO, as shown in the left panels of Fig.~\ref{fig:spectra_ppv}. The 3D singularity spectra of both $^{12}$CO and $^{13}$CO line data agree very well with a log-Poisson model. Indeed, such a log-Poisson model can even better fit the 3D singularity spectra in the range of $h\lesssim 0.5$. The 3D singularity spectra of the entire L291 cloud, derived from both molecular line PPV cubes, exhibit a clear log-Poisson character rather than a log-normal one, suggesting that filamentary structures dominate the morphology captured in the PPV data. The fractal dimension of the most singularity structures $D_\mathrm{min}$ is $\sim 1.6$ for the $^{12}$CO PPV cube and $\sim 1.8$ for the $^{13}$CO PPV cube, consistent with filamentary geometries embedded in a 3D space.

The 3D singularity spectra of the five ROIs, defined earlier from the $W_\mathrm{CO}$ maps,4 are presented in the middle and right panels of Fig.~\ref{fig:spectra_ppv}. Similar to Table~\ref{table:roi_2d}, the statistical properties of the PPV cubes for the five ROIs are summarized in Table~\ref{table:ppv_roi}. The dense ROIs~1, 3, and~4 exhibit broader spectra and lower $h_\mathrm{min}$ values than the diffuse ROIs~2 and~5. For $^{12}$CO, the spectrum of ROI~4 is narrower than those of ROIs~1 and~3, consistent with its relatively lower density. The diffuse ROIs~2 and~5 display nearly identical spectra in $^{12}$CO. For $^{13}$CO, the densest region (ROI~3) shows the broadest spectrum, whereas ROIs~1 and~4 exhibit similar spectral shapes and densities. The most diffuse region (ROI~5) presents the narrowest spectrum. ROI~2 shows a $^{13}$CO spectrum that differs markedly from those of the other regions.

We applied both log-normal and log-Poisson models to the 3D singularity spectra of $^{12}$CO and $^{13}$CO for each ROI, with the fitting details provided in Appendix~\ref{app:spectra}. For $^{12}$CO, the log-Poisson model provides a better fit to the singularity spectra of high-intensity ROIs, consistent with the results obtained for the full cloud. In the low-intensity ROIs, the log-Poisson model yields a superior fit, with improved fitting metrics. A pronounced asymmetry is also observed across all ROIs in $^{13}$CO, along with a better fit of the log-Poisson model. 

\section{Comparison between the integrated intensity map and PPV cube analyses}

The 3D singularity spectra $D(h)$ derived from the PPV cubes reproduce the trends observed in the $W_\mathrm{CO}$ maps, as well as the fitting results from the log-normal and log-Poisson models, indicating a consistency between the two data products. Specifically, regions with higher intensity or stronger dispersion tend to exhibit larger $\mu_h$ and $\sigma_h$, accompanied by smaller $h_\mathrm{min}$ and $D_\mathrm{min}$. 

Despite this agreement, systematic differences are evident. The PPV cubes yield smaller $\mu_h$, $\sigma_h$, and $h_{\mathrm{min}}$, indicating a more concentrated distribution of singularities. In addition, the tracer-dependent behavior differs: in PPV data, $\sigma_h$ is larger for $^{12}$CO ($\sim 0.28$) than for $^{13}$CO ($\sim 0.24$), opposite to the trend in integrated maps. Although the PPV analysis improves overall fitting quality, all subregions still show clear asymmetry in $D(h)$, with the log-Poisson model consistently outperforming the log-normal model, suggesting persistent intermittency in the turbulent cascade.

These differences mainly arise from projection effects and velocity information loss in the $W_{\mathrm{CO}}$ maps. Line-of-sight integration mixes multiple velocity components, artificially broadening the intensity distribution and enhancing apparent multifractality. In contrast, PPV cubes preserve velocity structure, reducing spatial blending and producing more localized and stable singularity spectra. Moreover, the PPV cubes contain a larger number of voxels, which significantly improves the quality of the singularity spectra and makes the statistical estimates more stable. This leads to a clearer preference for the log-Poisson model. In addition, optical depth effects further contribute to tracer-dependent differences, as $^{12}$CO traces more diffuse outer gas due to saturation, while $^{13}$CO probes denser regions.

Overall, PPV-based analysis provides a more physically consistent description of molecular cloud turbulence. While integrated intensity maps capture global statistical trends, they are biased by projection effects. By retaining velocity information and improving statistical sampling, PPV cubes offer a more robust framework for characterizing intermittency, multiscale structure, and turbulent energy cascade.

\section{Summary}
\label{sec:conclusion}

In this study, we applied a microcanonical multifractal analysis (MMA) framework combined with a sparse gradient filtering (SGF) preprocessing step to investigate the turbulent and hierarchical structures of the Lynds 291 molecular cloud. The analysis is performed on the MWISP $^{12}$CO (J=1--0) and $^{13}$CO (J=1--0) data of the cloud.

We first evaluated the local scaling behavior and scale invariance of both the 2D integrated intensity map $W_\mathrm{CO}$ and the 3D PPV data cube. The results show that the observational data of L291 exhibit multifractal characteristics, supporting the applicability of the MMA framework for probing multiscale turbulence and hierarchical complexity in molecular clouds. We then performed a reconstruction analysis based on the most singular components (MSCs) extracted by the MMA framework. The reconstructed structures successfully reproduce the dominant morphological features of the cloud, demonstrating that the identified singular structures retain important physical information.

We further compared the singularity spectra $D(h)$ derived from the $W_\mathrm{CO}$ map and the PPV cube, from global to local scales. The results indicate that variations in $D(h)$ among different subregions may be linked to the underlying gas density distribution. Regions with higher gas densities and a broader dynamic range tend to exhibit smaller minimum singularity exponents $h_\mathrm{min}$ and larger spectral widths $\sigma_h$, indicating enhanced intermittency and more developed hierarchical turbulent structures in these regions. In addition, systematic differences are observed between molecular tracers. Compared to $^{12}$CO, the singularity spectra $D(h)$ of $^{13}$CO display larger minimum fractal dimension $D_\mathrm{min}$ and greater parameter dispersion, implying stronger multifractal behavior. This disparity reflects the higher sensitivity of $^{13}$CO to more pronounced density fluctuations and deeper hierarchical structures within the molecular cloud.

The asymmetry of the spectra provides additional insight. The singularity spectra derived from the $W_\mathrm{CO}$ map tend to follow a log-normal model in high-intensity regions, whereas low-intensity regions are better described by a log-Poisson model, suggesting a relatively more homogeneous turbulent field. In contrast, the spectra derived from the PPV cube generally favor the log-Poisson model, implying sparse and intense energy dissipation events. It is important to note that none of the cases can be adequately described by a single theoretical model, reflecting the intrinsic complexity of the observational data.

Overall, the MMA framework combined with SGF preprocessing provides a computationally efficient approach for investigating the multifractal nature of molecular clouds using CO spectral line PPV data cubes. The results obtained for L291 offer insights into how existing Galactic CO surveys can be used to systematically explore the hierarchical structures and turbulent properties of molecular clouds.

\begin{acknowledgements}
This work was supported by the National Natural Science Foundation of China (U2031202). This research made use of the data from the MWISP project, which is a multi-line survey in $^{12}$CO/$^{13}$CO/C$^{18}$O along the northern galactic plane with the PMO $13.7 \, \mathrm{m}$ telescope. We are grateful to all the members of the MWISP working group, particularly the staff members at the PMO $13.7 \, \mathrm{m}$ telescope, for their long-term support. MWISP was sponsored by National Key R\&D Program of China with grants 2023YFA1608000 \& 2017YFA0402701 and by CAS Key Research Program of Frontier Sciences with grant QYZDJ-SSW-SLH047.
\end{acknowledgements}

%

\bibliographystyle{aa} 
\bibliography{references} 

\begin{appendix}




\onecolumn

\setlength{\floatsep}{6pt}
\setlength{\intextsep}{4pt}
\setlength{\textfloatsep}{8pt}
\setlength{\multicolsep}{2pt}
\setlength{\abovedisplayskip}{4pt}
\setlength{\belowdisplayskip}{4pt}
\setlength{\abovedisplayshortskip}{2pt}
\setlength{\belowdisplayshortskip}{3pt}
\makeatletter
\setlength{\@fptop}{0pt}
\setlength{\@fpbot}{0pt plus 1fil}
\makeatother

\section{Local correlation singularity measure}
\label{app:lcsm}

\begingroup
\nolinenumbers
\fontsize{9.5}{10.5}\selectfont
\begin{multicols}{2}

In this work, the singularity exponents $h({\bf x})$ were calculated using the local correlation singularity measure (LCSM) developed by \citet{2013IJCMB..90.1693P}, which is applicable to signals of arbitrary dimension $d$. The method is based on the idea that the local singularity of a signal is related to its predictability from neighboring points. The LCSM quantifies this local unpredictability by comparing the original gradients with those reconstructed from neighboring information, thereby providing a measure for estimating the local singularity exponents.

For each point ${\bf x}$, a local neighborhood containing the central point and its $2d$ nearest neighbors along the coordinate axes was considered. The corresponding signal vector was first detrended to remove local offsets. The cross-gradient operators were then applied along each coordinate direction to obtain the local gradient vectors. Their central components, denoted by $A_i$, were stored and subsequently set to zero. The remaining gradient information was used to reconstruct the local signal through the cross-reconstruction operators. The cross-gradient operators were then applied to the reconstructed signal to obtain the corresponding central gradient components $\rho_{i,0}$. The LCSM was defined as
\begin{equation}
    \mathbb{T}_\Psi s({\bf x}) = \sqrt{\sum_{i=1}^{d} (A_i-\rho_{i,0})^2}
\label{eq:lcsm}
\end{equation}
The local singularity exponent was then estimated as
\begin{equation}
    h({\bf x}) \simeq \frac{\log[ \mathbb{T}_\Psi s({\bf x}) /\langle \mathbb{T}_\Psi s({\bf x}) \rangle]}{\log r_0},
\label{eq:lcsm_h}
\end{equation}
where $\langle \cdot \rangle$ denotes the spatial average of the LCSM and $r_0$ is the smallest accessible normalized scale. The finite-scale correction term was neglected.

For the 2D integrated intensity maps, we set $d=2$, corresponding to a five-point neighborhood $(l, b)$. For the 3D PPV cubes, we set $d=3$, corresponding to a seven-voxel neighborhood $(l, b, v / \alpha)$. Thus, the singularity exponents were calculated directly from the corresponding 2D or 3D neighborhood information. We note that \citet{2021A&A...649A..33Y} presented a related 2D formulation of the local correlation measure.

\end{multicols}
\endgroup

\section{Multifractal results: singularity spectra and corresponding multifractal parameters}
\label{app:spectra}

\nolinenumbers

\noindent\begin{minipage}{\linewidth}
\centering

\includegraphics[width=0.26\linewidth]{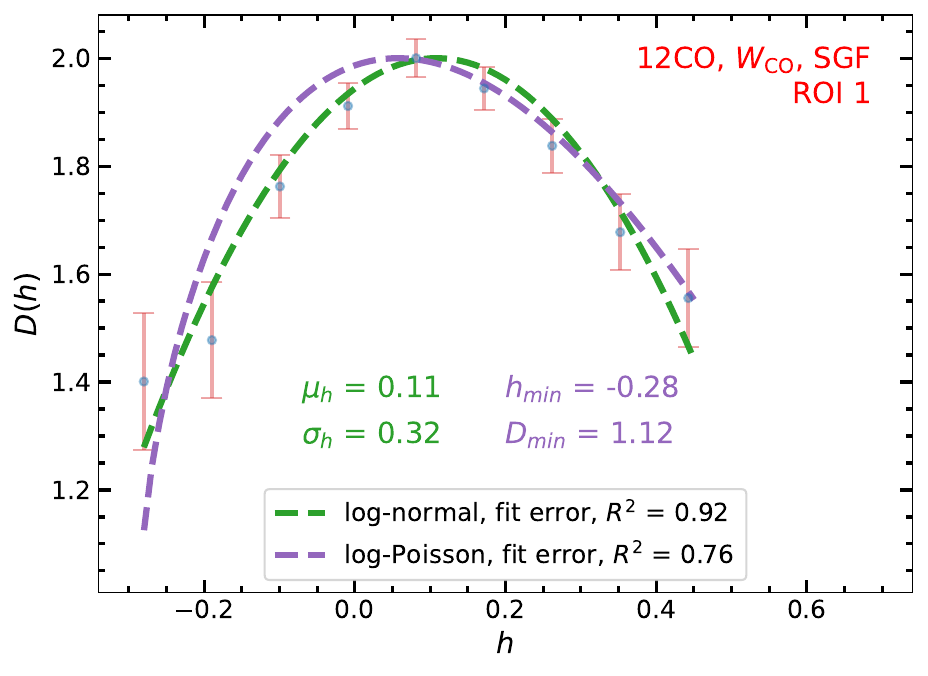}
\includegraphics[width=0.26\linewidth]{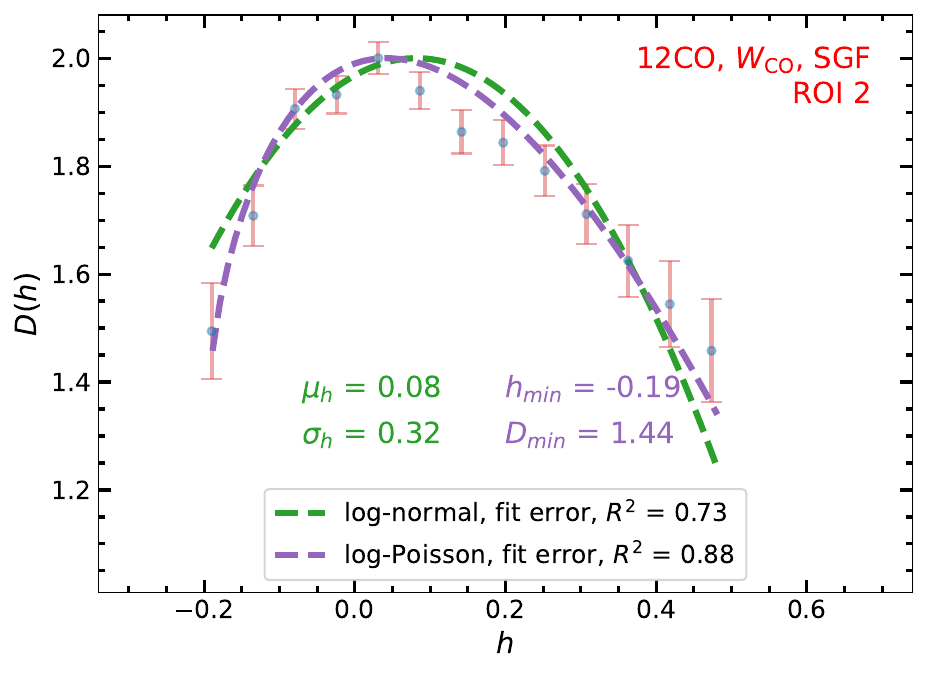}
\includegraphics[width=0.26\linewidth]{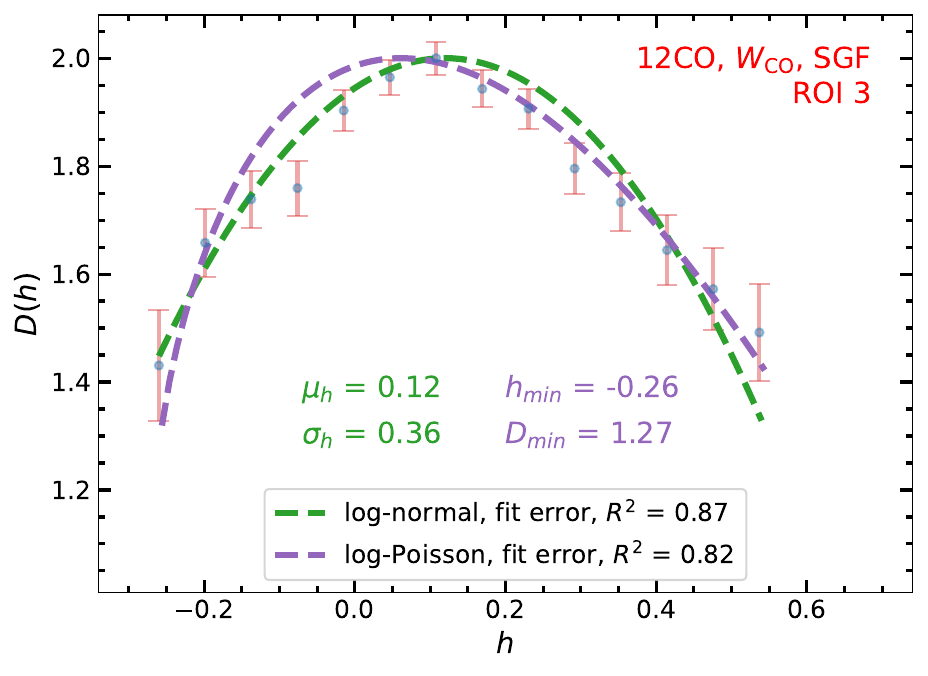}
\par\nointerlineskip
\vspace{1pt}

\includegraphics[width=0.26\linewidth]{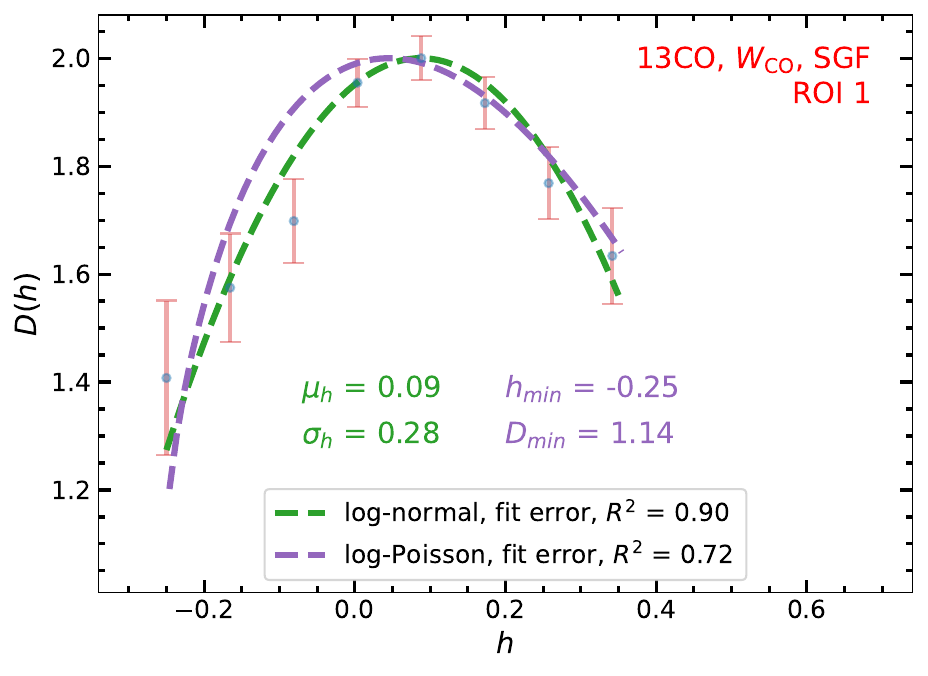}
\includegraphics[width=0.26\linewidth]{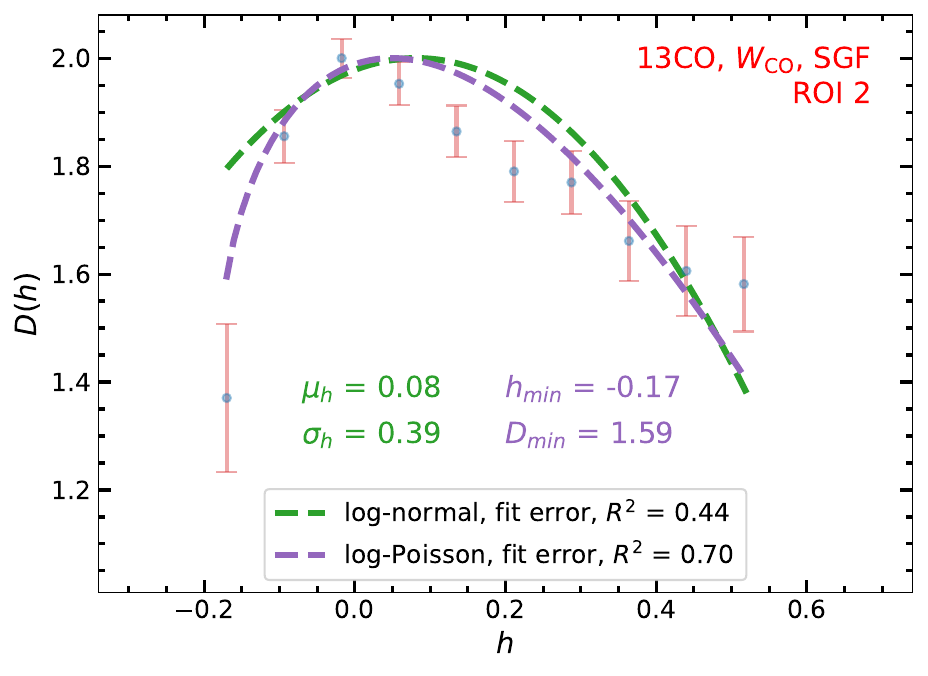}
\includegraphics[width=0.26\linewidth]{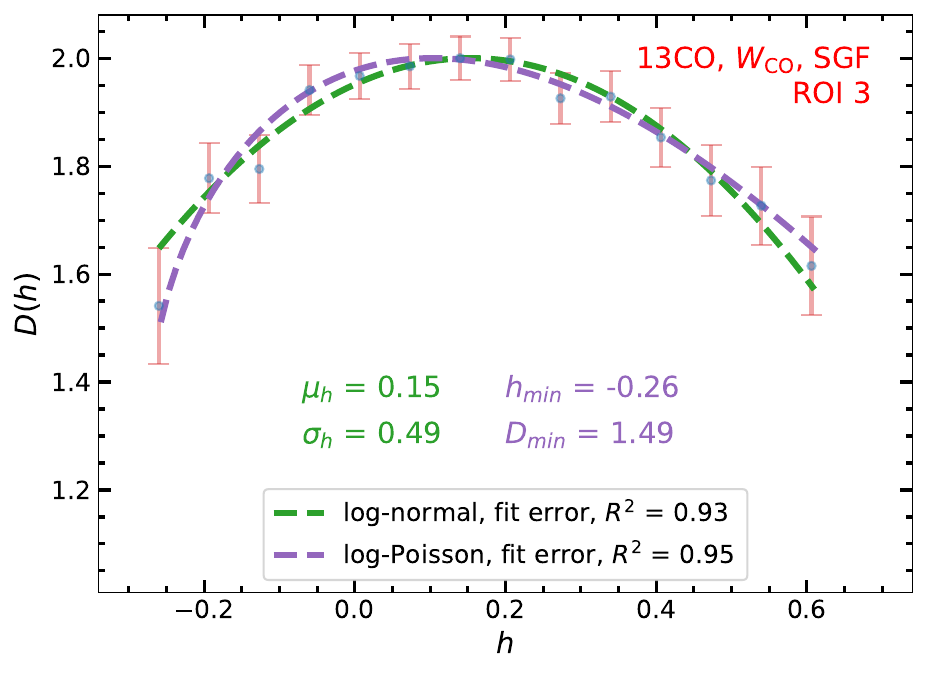}
\par\nointerlineskip
\vspace{1pt}

\includegraphics[width=0.26\linewidth]{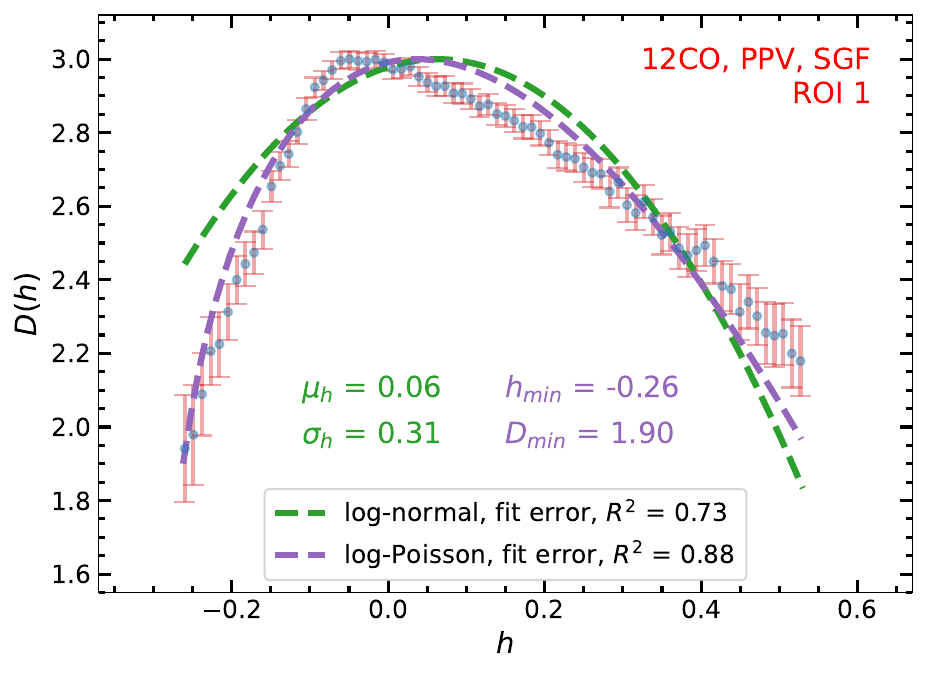}
\includegraphics[width=0.26\linewidth]{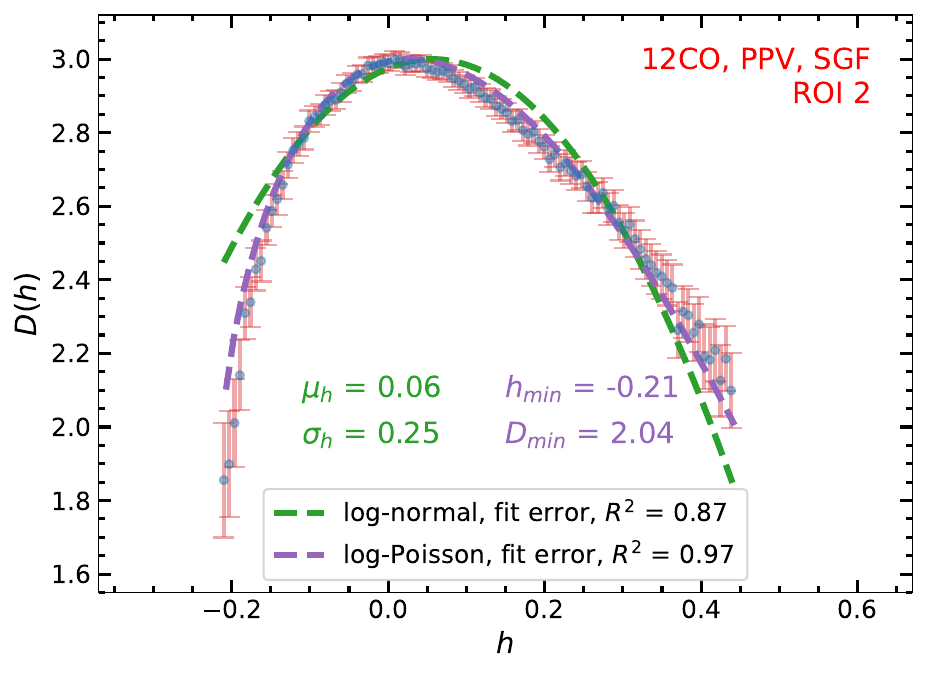}
\includegraphics[width=0.26\linewidth]{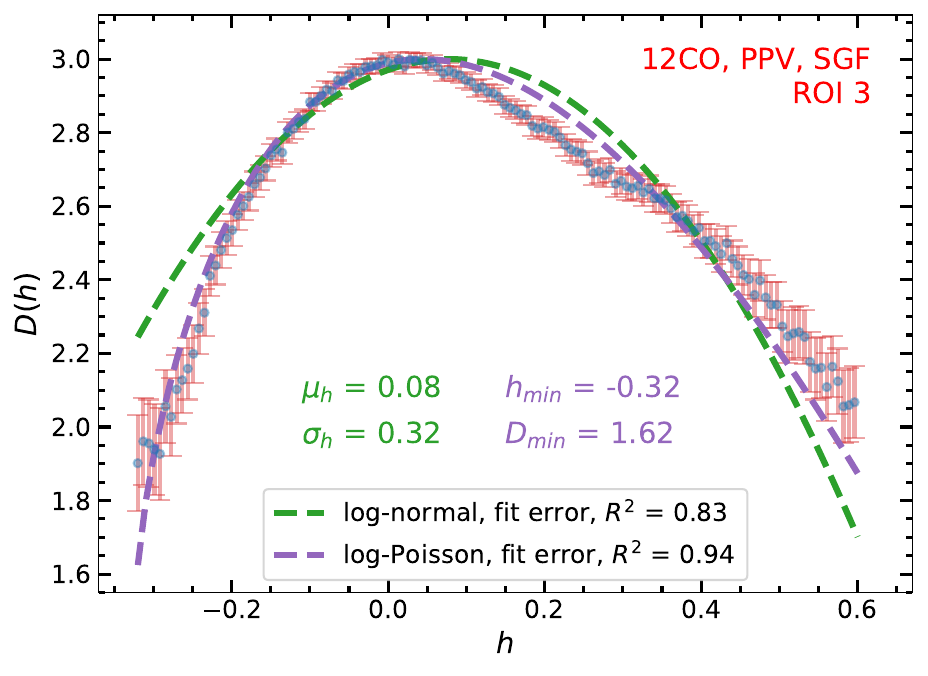}
\par\nointerlineskip
\vspace{1pt}

\includegraphics[width=0.26\linewidth]{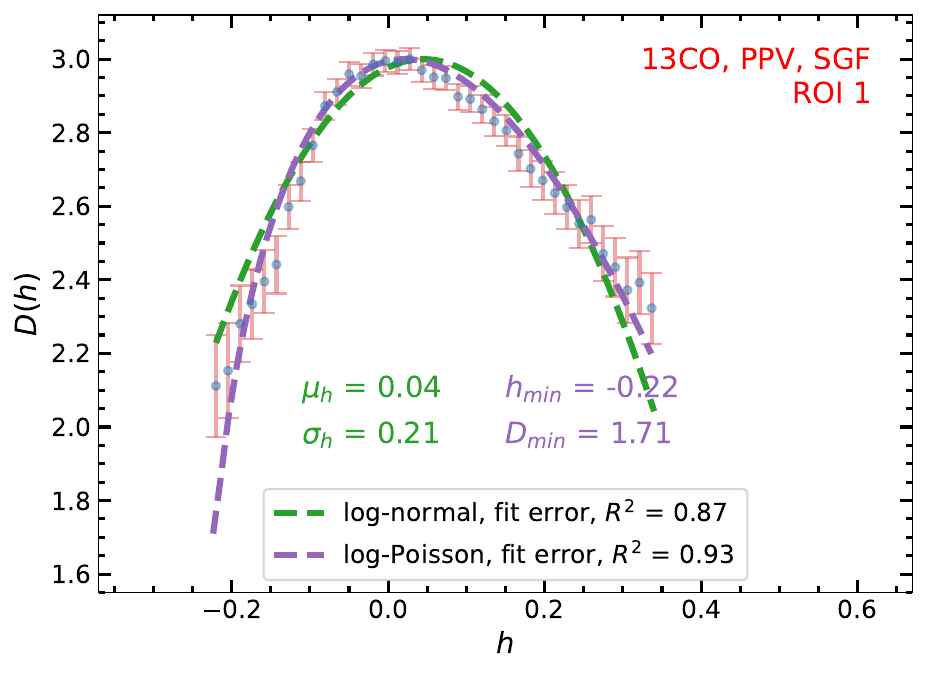}
\includegraphics[width=0.26\linewidth]{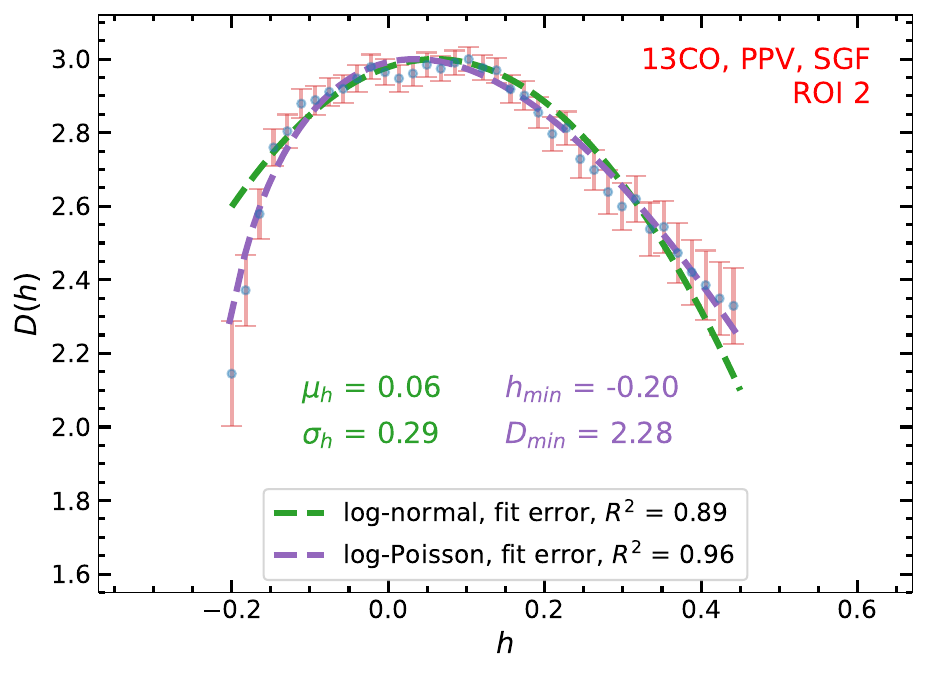}
\includegraphics[width=0.26\linewidth]{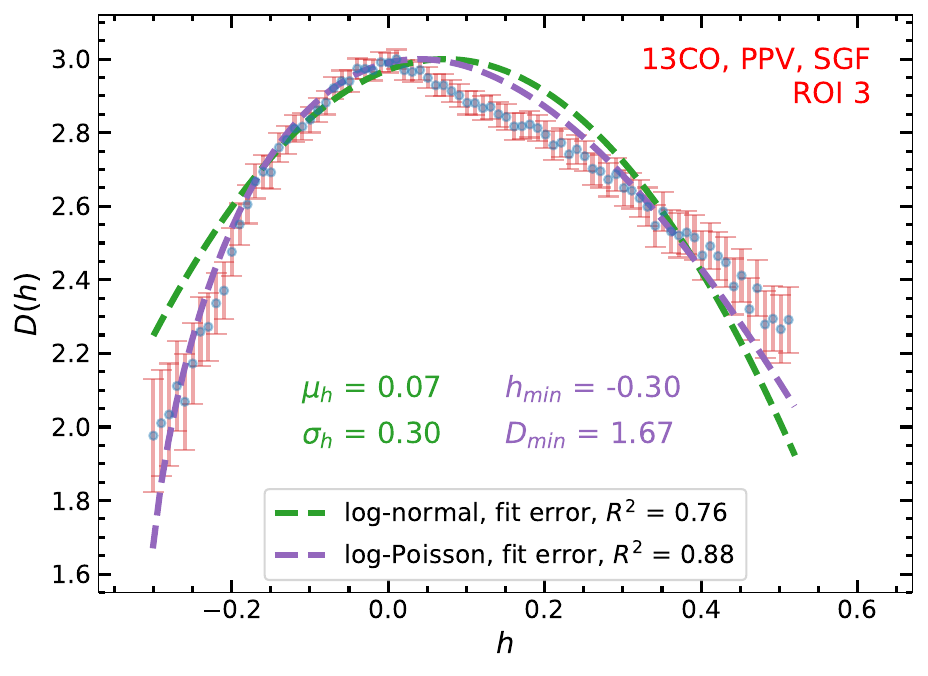}

\captionof{figure}{
Singularity spectra $D(h)$ with error bars and corresponding log-normal and log-Poisson fits for ROIs 1--3 (from left to right). From top to bottom, the rows show the results for the $^{12}$CO and $^{13}$CO integrated intensity maps, followed by those for the $^{12}$CO and $^{13}$CO PPV cubes. The fitted multifractal parameters and coefficients of determination ($R^2$) are indicated in each panel.
}
\label{fig:app_roi123}

\end{minipage}

\newpage

\noindent\begin{minipage}{\linewidth}
\centering

\includegraphics[width=0.42\linewidth]{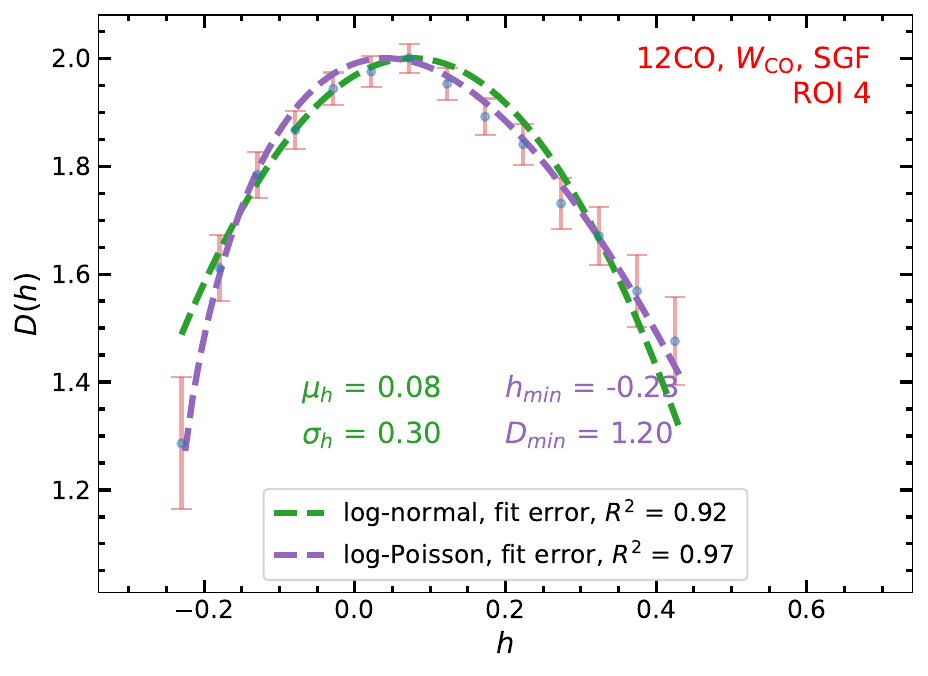}
\includegraphics[width=0.42\linewidth]{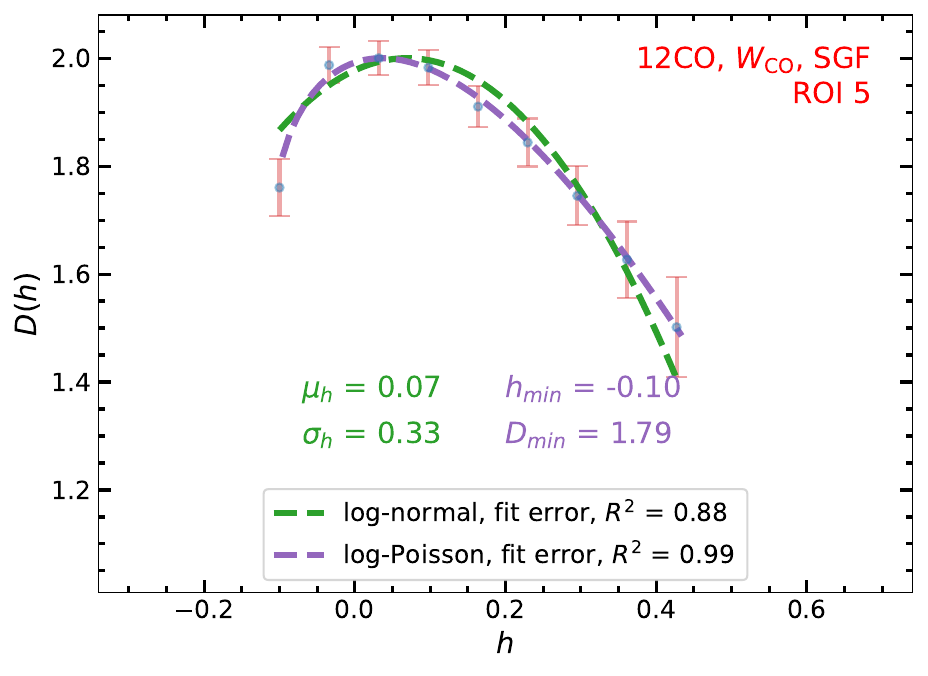}
\par\nointerlineskip
\vspace{1pt}

\includegraphics[width=0.42\linewidth]{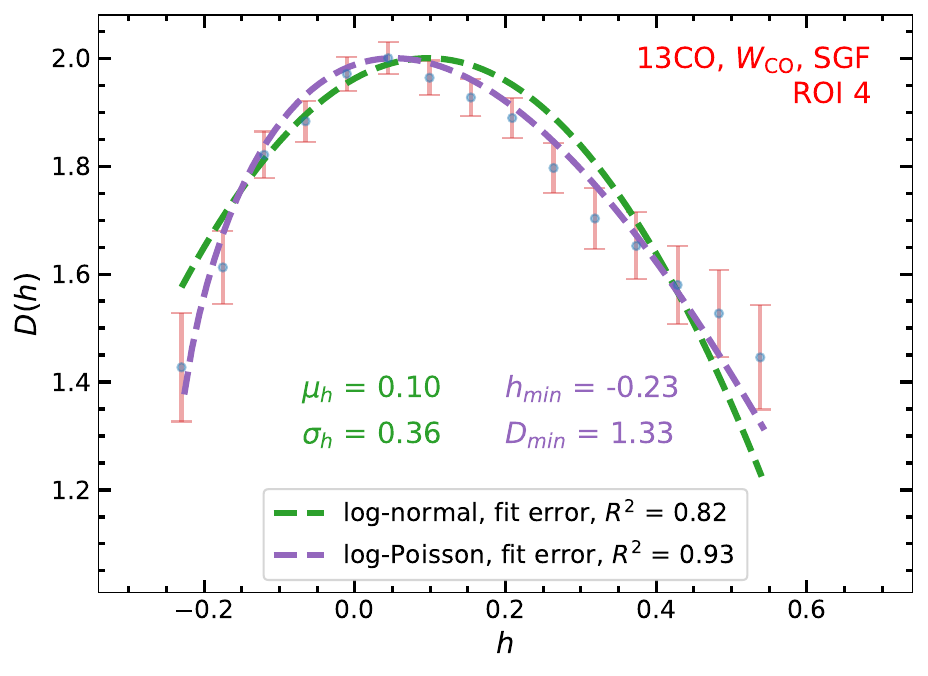}
\includegraphics[width=0.42\linewidth]{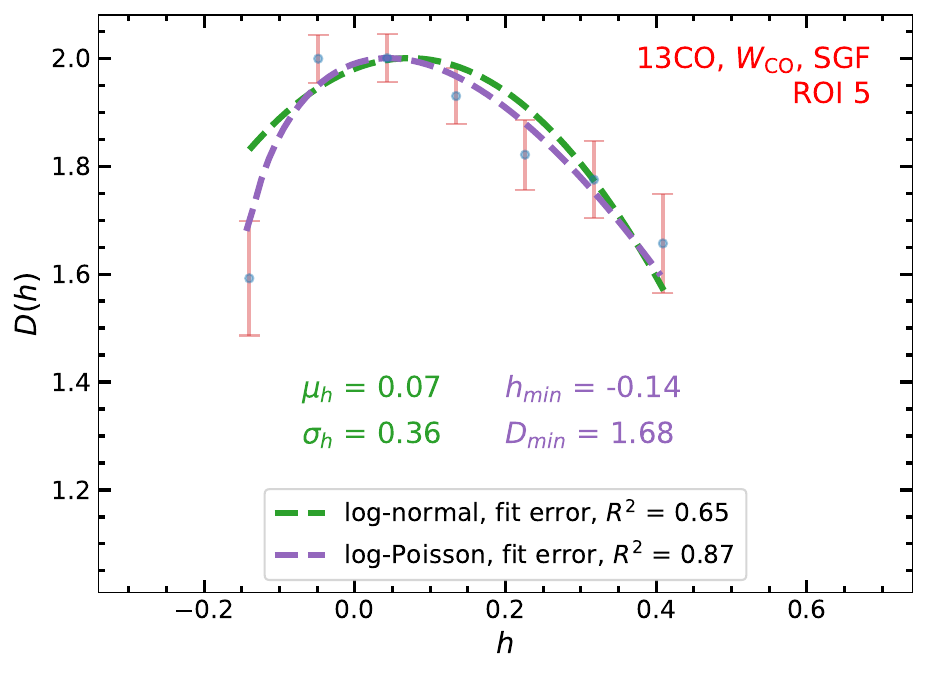}
\par\nointerlineskip
\vspace{1pt}

\includegraphics[width=0.42\linewidth]{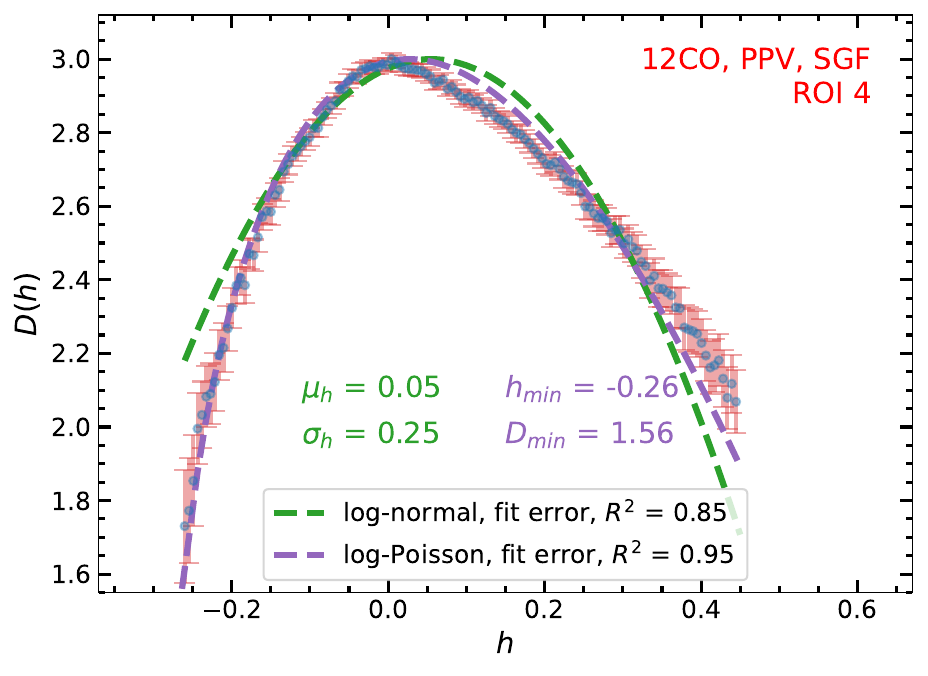}
\includegraphics[width=0.42\linewidth]{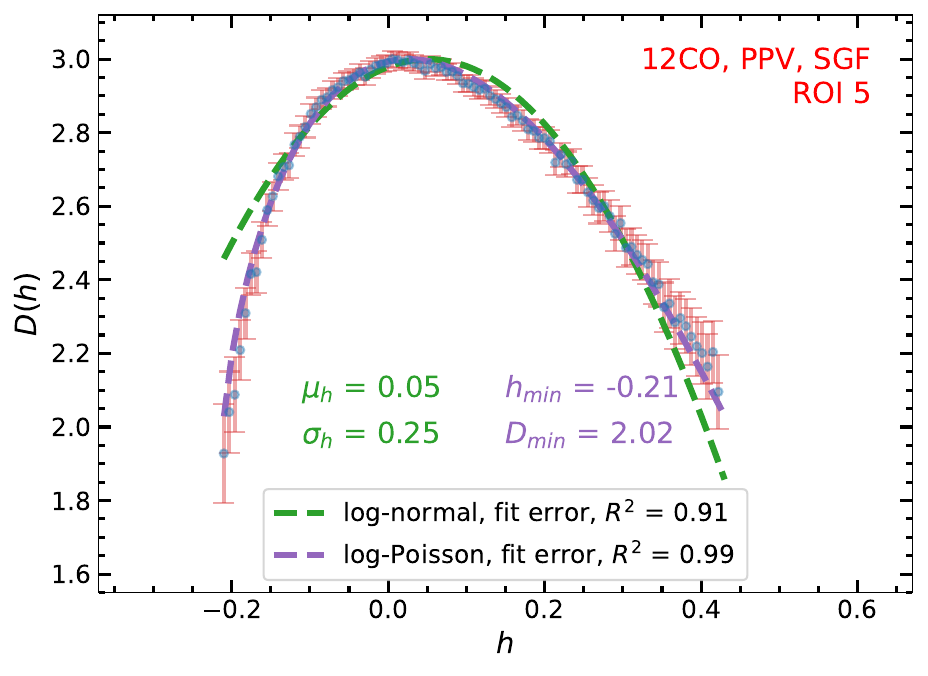}
\par\nointerlineskip
\vspace{1pt}

\includegraphics[width=0.42\linewidth]{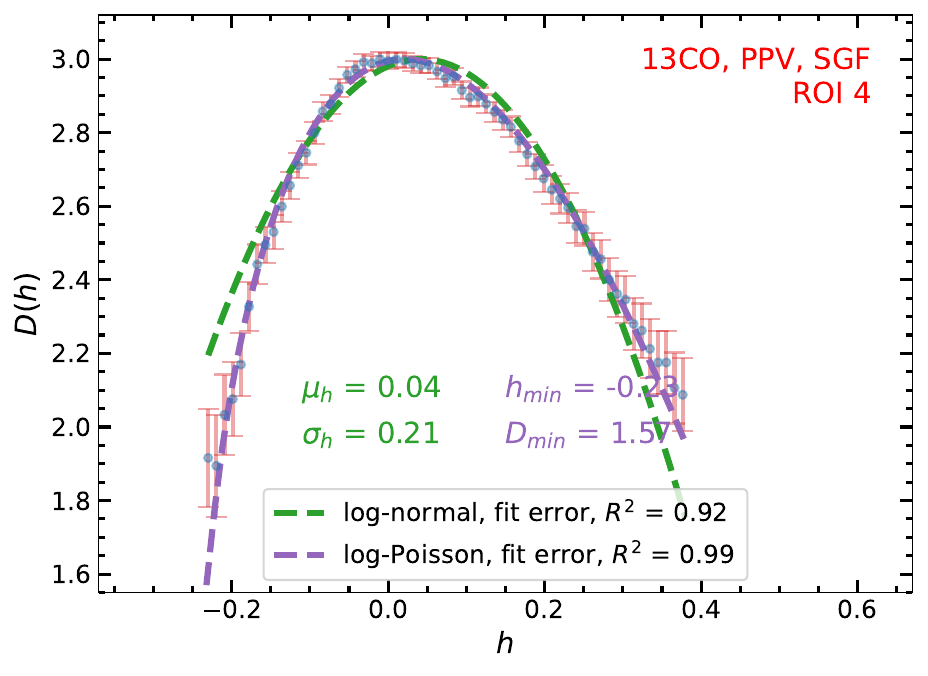}
\includegraphics[width=0.42\linewidth]{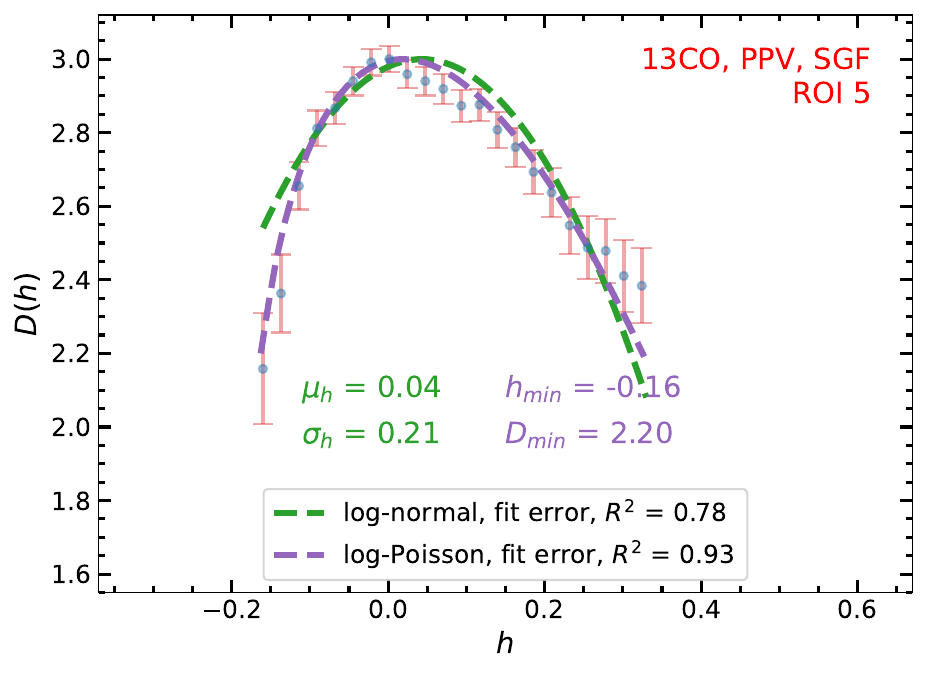}

\captionof{figure}{
Same as Fig.~\ref{fig:app_roi123}, but for ROI 4 (left column) and ROI 5 (right column).
}
\label{fig:app_roi45}

\end{minipage}

\end{appendix}
\end{document}